\documentclass[10pt,letterpaper,journal]{IEEEtran}
\usepackage{amsmath,amsfonts,amssymb,mathtools,amsthm}
\usepackage[ruled,vlined,linesnumbered]{algorithm2e}
\usepackage{array,textcomp,stfloats,url,verbatim,graphicx}
\usepackage{cite}
\usepackage{xspace}
\usepackage{pifont,wrapfig}
\usepackage{multirow,makecell}
\usepackage[table,xcdraw]{xcolor}
\usepackage{tikz}
\usepackage{enumitem}
\setlist[itemize]{leftmargin=*}
\usepackage{tabularx,bbding,booktabs}
\usepackage{subcaption}
\usepackage{hyperref}
\hypersetup{hidelinks}
\newcommand{\attname}{\textit{HybridOP}\xspace}

\newtheorem{assumption}{Assumption}
\newtheorem{remark}{Remark}
\newtheorem{theorem}{Theorem}

\allowdisplaybreaks[4]
\newif\ifrevisionblue
\revisionbluefalse
\newcommand{\revisioncolor}{\ifrevisionblue\color{blue}\fi}
\DeclareRobustCommand{\rev}[1]{{\revisioncolor #1}}
\newenvironment{revisionblock}{\par\begingroup\revisioncolor}{\par\endgroup}
\begin{document}

\title{Breaking the Wall: Unifying Heterogeneous Edge Accelerators into Pipeline Parallelism for Collaborative LLMs Fine-tuning}

\author{Yan Li, Xiao Zhang, Tianen Song, Mingyi Li, Mengbai Xiao, Xu Chen, Dongxiao Yu
\thanks{
Yan Li, Xiao Zhang, Tianen Song, Mingyi Li, Mengbai Xiao, and Dongxiao Yu are with the School of Computer Science and Technology, Shandong University, Qingdao 266237, China. Email: yhyanli@mail.sdu.edu.cn, xiaozhang@sdu.edu.cn, sorange@mail.sdu.edu.cn, limee@mail.sdu.edu.cn, xiaomb@sdu.edu.cn, dxyu@sdu.edu.cn.
}\thanks{Xu Chen is with the School of Computer Science and Engineering, Sun Yat-sen University, Guangzhou 510275, China, and also with the Shenzhen Institute of Artificial Intelligence and Robotics for Society, Shenzhen 518172, China (e-mail: chenxu35@mail.sysu.edu.cn).}
}

\maketitle

\begin{abstract}
On-device collaborative fine-tuning of Large Language Models (LLMs) is crucial for tailoring models to specific tasks while maintaining data privacy at the edge, but heterogeneous edge accelerators pose significant challenges due to their different computational capabilities. In particular, the backward performance of some edge neural processing units (e-NPUs) can be up to 10 times lower than their forward performance. 
To address this, we propose \attname, a hybrid optimization pipeline parallelism that employs zeroth-order optimization to estimate gradients without any backward propagation on e-NPUs, while using conventional first-order optimization on e-GPUs for accurate gradient computation. 
To efficiently coordinate these heterogeneous devices, we develop a cost model that captures the distinct costs of unperturbed forward/backward computation and repeated perturbed forward passes, together with communication and memory overhead. 
Based on this model, we design a heterogeneity-aware layer partition planner that jointly searches the e-NPU/e-GPU layer boundary and two execution-time limits, decomposing the global partition problem into two dynamic programming subproblems to efficiently find the layer allocation with minimum modeled latency. 
We further introduce a zeroth-order early-exit fine-tuning mechanism that uses otherwise idle e-NPU time for additional local perturbation passes, without traversing the e-GPUs. 
We establish a convergence bound for the combined full-model and early-exit updates, characterizing their estimation bias and variance. We implement \attname on a heterogeneous testbed with 4 e-NPUs and 6 e-GPUs, and evaluate it using LLaMA-3.2-3B and LLaMA-3.1-8B. Experimental results show that \attname achieves up to $1.8\times$ higher throughput, reduces time to target performance by up to 46.9\%, and improves computation utilization by up to 27.7\% compared with Asteroid, while maintaining comparable task performance.
\end{abstract}

\begin{IEEEkeywords}
On-device Collaborative Fine-tuning, Heterogeneous Edge Accelerators, Hybrid Optimization Pipeline Parallelism.
\end{IEEEkeywords}

\section{Introduction}
\label{sec:intro}



\IEEEPARstart{L}{arge} Language Models (LLMs), such as GPT~\cite{brown2020language}, LLaMA~\cite{dubey2024llama}, and DeepSeek~\cite{liu2024deepseek} have demonstrated promising cross-task generalization, fundamentally redefining performance boundaries in language modeling and reasoning domains. 
On-device LLMs fine-tuning~\cite{qin2024enabling, shen2025will} can leverage locally collected data to specialize LLMs while preserving data privacy, making it a widely utilized approach in privacy-sensitive edge applications.
However, the massive memory and computation overhead of LLMs pose challenges for deployment on the resource-constrained edge devices. 
Some existing works use compression techniques such as model pruning~\cite{jiang2022model, frantar2023sparsegpt, xu2025lightweight}, quantization~\cite{zhou2025gsq, gao2025federated} and distillation~\cite{chen2025c2kd} to construct lightweight models dedicated to the edge devices. 
In addition, kinds of 
attention optimization methods~\cite{yin2025dynamic,liu2024mobilellm} and memory management approaches~\cite{liaw2025memascend, wang2022melon, rajbhandari2020zero} can better utilize edge device resources and thus enable efficient deployment. 

\begin{figure}[t]
  \centering
  \includegraphics[width=0.95\linewidth]{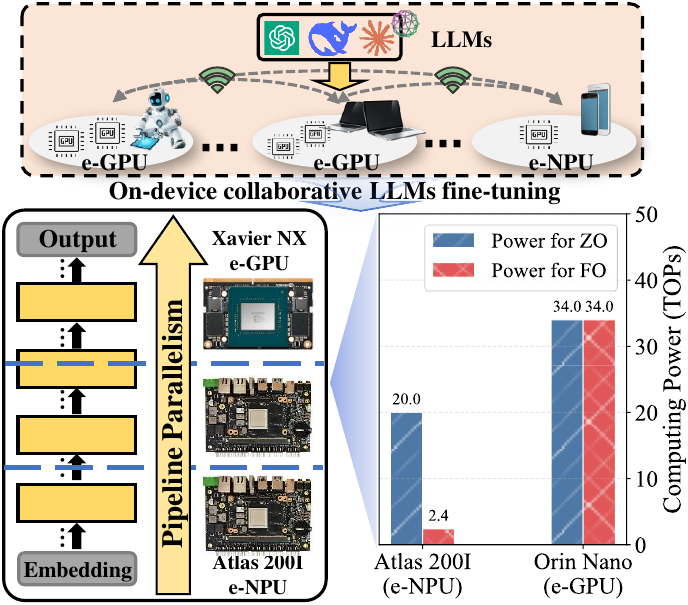}
  \vspace{-0.2em}
  \caption{
  Different computing power for zeroth-order optimization (ZO) and first-order optimization (FO) on heterogeneous e-NPUs and e-GPUs. 
  }
  \vspace{-1.1em}
  \label{fig:different_mode}
\end{figure}

In contemporary edge computing environments, such as those found in mobile robotic swarms~\cite{islam2024parallel} and intelligent transportation systems~\cite{zhou2024adaptive}, there typically exist a multitude of trusted idle devices equipped with modest yet non-negligible computational and memory capabilities~\cite{zeng2020coedge, zhao2018deepthings}, as shown in Fig.\ref{fig:different_mode}. 
For instance, research laboratories or industrial settings frequently deploy various mobile endpoints, including embedded devices, industrial tablets and specialized computing nodes. 
These auxiliary devices typically communicate with the primary device that executes on-device tasks, and can be utilized as additional computing resources to speed up computation. 
Therefore, from the perspective of distributed systems, orchestrating nearby devices into a resource pool can significantly facilitate on-device LLMs fine-tuning~\cite{ye2024asteroid}.

Recent works on on-device collaborative fine-tuning of LLMs~\cite{ma2025splitfrozen, ye2024asteroid, ouyang2024pluto, hao2021eddl, li2025ringada, chen2025confidant} leverage these edge devices and private data to employ various parallelisms to fine-tune LLMs at the edge, achieving rapid LLMs localization.
For instance, \emph{Confidant}~\cite{chen2025confidant} develops a pipeline training mechanism and memory-adaptive partition planner to ensure efficient distributed training. 
\emph{Asteroid}~\cite{ye2024asteroid} adopts a hybrid pipeline parallelism fusing pipeline parallelism and data parallelism, and partitions the layers for improving throughput. 
\emph{SplitFrozen}~\cite{ma2025splitfrozen} partitions LLMs into  frozen layers and fine-tuning layers for heterogeneous devices, and optimizes backward propagation in the pipeline. 

However, in real-world edge scenarios, current edge devices are equipped with diverse edge AI accelerators, including edge graphics processing units (e-GPUs) and edge neural processing units (e-NPUs).  
These e-GPUs and e-NPUs exhibit significant differences in hardware architectures, computing power, etc.~\cite{chen2025heterollm, wei2025agent, jung2023accelerating}. 
Specifically, most e-NPUs are designed for inference tasks with only
forward propagation (FP), \rev{and offer limited or inefficient support (\textit{BroadcastGradient} and \textit{ReluGrad} operations)
for the backward propagation (BP) needed in fine-tuning}
\cite{jeong2022band, xu2024fwdllm}. 
As shown by our measurements on \emph{Atlas 200I} (e-NPU) in Fig.~\ref{fig:different_mode}, its computing power for only forward propagation is 20 \emph{TOPS}, but drops by about 10× to 2.4 \emph{TOPS} during backward propagation. 
This is quite different from e-GPUs like \emph{Jetson Orin Nano}, the computing power for forward propagation (FP) and backward propagation (BP) remains the same 34 \emph{TOPS}. 
Consequently, when implementing the existing parallelisms to unify
e-NPUs and e-GPUs for LLMs fine-tuning, the slow backward propagation
on e-NPUs \rev{can increase} the overall latency.

Thus in this work, we propose a hybrid optimization pipeline parallelism, namely \attname, unifying the e-NPUs and e-GPUs for efficient LLMs fine-tuning, which can \textit{fully unleash the forward-propagation computing power of e-NPUs}, \textit{maximize heterogeneous resource utilization}, and \textit{accelerate the overall fine-tuning convergence}. 
By estimating gradients through forward-only computation, e-NPUs avoid the inefficient backward propagation that limits their participation in conventional training pipelines, while e-GPUs retain accurate gradient computation through backpropagation. This design allows both types of accelerators to contribute to a single fine-tuning pipeline according to their computational capabilities.
However, integrating these two optimization methods introduces two challenges. 

(1) \emph{How to partition LLM layers across heterogeneous accelerators to minimize iteration latency?} We develop a cost model that captures unperturbed forward/backward computation, perturbed forward passes, communication, and memory overhead. Based on this model, we design a heterogeneity-aware layer partition planner that jointly searches the e-NPU/e-GPU layer boundary and two execution-time limits, one for unperturbed forward/backward computation and the other for perturbed forward computation. By fixing these decisions, the planner decomposes the global layer allocation into two subproblems, which are solved by separate dynamic programs to find the layer partition that minimizes modeled iteration latency.

(2) \emph{How to utilize the idle computation capacity of e-NPUs without increasing pipeline latency?} After completing their full-model forward passes, e-NPUs may remain idle while e-GPUs continue backward computation and perturbed forward passes. Increasing the number of full-model perturbations would introduce additional computation on e-GPUs. To address this challenge, we introduce a ZO early-exit fine-tuning mechanism that places a frozen copy of the pretrained output head on the last e-NPU. It performs additional perturbation-based gradient estimation using only the e-NPU submodel, without traversing the e-GPUs, thereby exploiting otherwise idle e-NPU time to improve computation utilization and fine-tuning stability.

We have implemented \attname using PyTorch and torch\_npu libraries with 1300+ lines of code. 
We evaluate \attname with different large-scale models and fine-tuning tasks in the heterogeneous testbed, including the e-NPUs: \emph{Huawei Atlas 200I DK A2}, and e-GPUs: \emph{NVIDIA Jetson Orin, Xavier}.
Experimental results show that \attname achieves up to 1.8$\times$ higher throughput, reduces time to target performance by up to 46.7\%, and improves computation utilization by up to 27.7\% compared with Asteroid, while maintaining comparable task performance. The main contributions are summarized as follows. 
\begin{itemize}
\setlength{\itemsep}{0pt}
\setlength{\parsep}{0pt}
\setlength{\parskip}{0pt}
    \item We propose \attname, a hybrid pipeline parallelism that integrates forward-only zeroth-order optimization on e-NPUs with first-order optimization on e-GPUs, enabling heterogeneous accelerators to collaboratively fine-tune LLMs within a single pipeline.
    \item \rev{The core design of \attname system addresses two key challenges: \textit{LLM layers partitioning} and \textit{computational utilization improvement} across heterogeneous e-GPUs and e-NPUs. We develop a cost-model-driven planner that jointly searches the e-NPU/e-GPU layer boundary and two execution-time limits, decomposing layer allocation into two dynamic programs to efficiently find the minimum-latency partition. We further introduce a ZO early-exit mechanism that exploits idle e-NPU time for additional gradient estimation without involving e-GPUs.}
    \item \rev{We provide a theoretical analysis establishing an $O(T^{-1/2})$ convergence rate to stationarity for \attname, matching the standard rate for stochastic non-convex optimization. Extensive experiments further demonstrate its effectiveness. Compared with Asteroid, \attname improves computation utilization by up to 27.7\%, achieves up to $1.8\times$ throughput, and reduces training time to target performance by up to 46.9\% when fine-tuning LLaMA-3.1-8B with four e-NPUs and six e-GPUs.}
\end{itemize}

\section{Preliminary}
\label{sec:preliminary}
Unlike the BP-enable accelerators (e-GPUs) that compute gradients by backward propagation,
the BP-free accelerators (e-NPUs) estimate gradients based on the directional derivatives using \textbf{only forward propagation}~\cite{malladi2023fine}.
Specifically, when fine-tuning LLM $\Theta$ using parameter-efficient methods like LoRA~\cite{hu2022lora}, with trainable parameters \rev{$\theta=(\theta_N,\theta_G)$} and the loss function $\mathcal{L}$ of $\Theta$, the estimated gradient on a mini-batch \rev{$\mathcal B$} can be calculated as follows:
\begin{revisionblock}
\begin{equation}
\widehat{\nabla}_{\theta_N}\mathcal L
=\frac{\mathcal L(\theta_N+\mu z,\theta_G;\mathcal B)-\mathcal L(\theta;\mathcal B)}{\mu}\,z=g(\boldsymbol{z})\boldsymbol{z},
\label{eq:directional}
\end{equation}
\end{revisionblock}
where \rev{$\mathcal L(\theta_N+\mu z,\theta_G;\mathcal B)$} represents the loss of the trainable parameters \rev{$\theta_N$} after perturbation in the direction \rev{$z\sim\mathcal N(0,I_d)$}, which is a randomized perturbation of trainable parameters. 
$\theta_G$ is held fixed, and the fixed model $\Theta$ is omitted from the loss notation.
$d$ represents the size of \rev{$\theta_N$} and \rev{$\mu$ represents the perturbation radius}.
\rev{The finite-difference quotient estimates the directional derivative along $z$.}
$g(\boldsymbol{z})=\frac{\mathcal L(\theta_N+\mu z,\theta_G;\mathcal B)-\mathcal L(\theta;\mathcal B)}{\mu}$ denotes the directional derivatives for the randomized direction $\boldsymbol{z}$.
Therefore, based on two forward propagations, we can obtain the descent scale of \rev{$\theta_N$} in the direction \rev{$z$}.

\begin{figure}[t]
	\centering
	\begin{subfigure}{0.67\linewidth}
		\centering
		\includegraphics[width=1.0\linewidth]{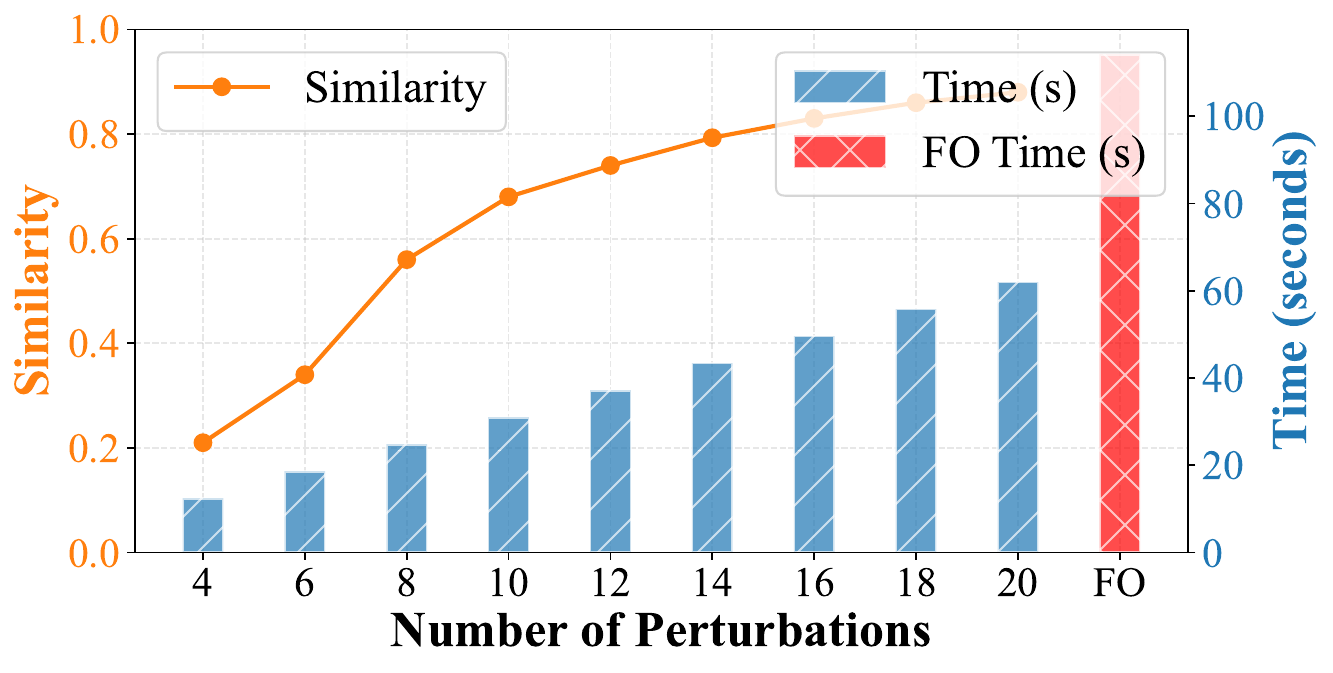}
		\caption{Gradient similarity and time costs \\ across different numbers of perturbations.}
		\label{fig:parametersize_perturbation}
	\end{subfigure}
	\centering
	\begin{subfigure}{0.315\linewidth}
		\centering
		\includegraphics[width=1.0\linewidth]{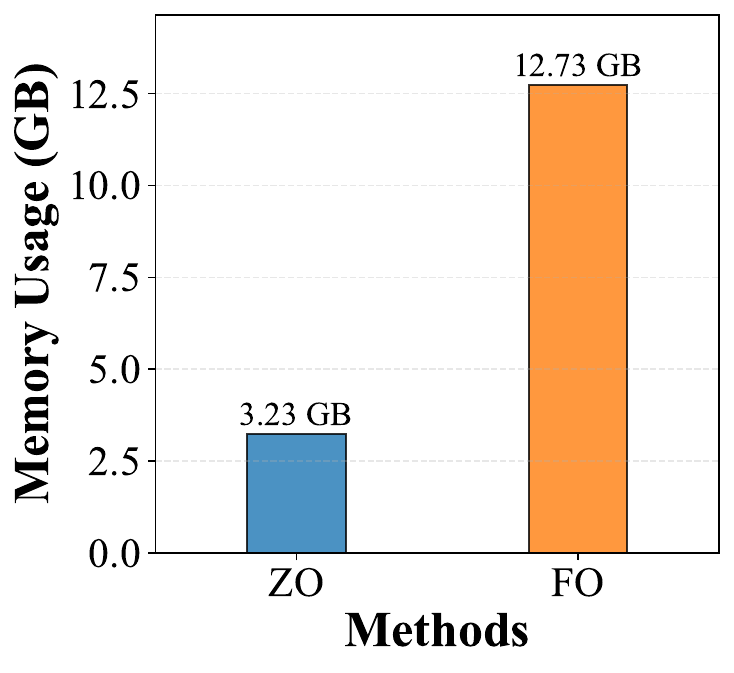}
		\caption{Memory overhead across different optimization methods.}
		\label{fig:zo_fo_memory}
	\end{subfigure}
	\caption{Effectiveness of zeroth-order optimization in terms of computing utilization and memory overhead.}
  \vspace{-0.5em}
	\label{fig:gradients_comparison}
\end{figure}

Fig.\ref{fig:parametersize_perturbation} shows the similarity between the estimated gradient and the accurate gradient calculated by first-order optimization with backward propagation.
Furthermore, we observe that adding perturbations could make the estimated gradients more similar to the BP gradients while still achieving lower execution time than first-order optimization.
Therefore, to reduce estimation variance and stabilize fine-tuning, the estimated gradients can be computed by averaging over $Q$ independently sampled directions \rev{$z_q\sim\mathcal N(0,I_d)$} as follows:
\begin{revisionblock}
\begin{equation}
\widehat{\nabla}_{\theta_N}\mathcal L
=\frac1Q\sum_{q=1}^{Q}
\frac{\mathcal L(\theta_N+\mu z_q,\theta_G;\mathcal B)-\mathcal L(\theta;\mathcal B)}{\mu}\,z_q.
\label{eq:number_zeroth}
\end{equation}
\end{revisionblock}
In addition, estimating gradient with zeroth-order optimization
eliminates the need for backward propagation and intermediate activation conservation, thereby reducing memory consumption, as shown in Fig.\ref{fig:zo_fo_memory}.

\section{HybridOP System Design}
\label{sec:execution}

\subsection{Overview}
\label{sec:update_protocol}
\begin{revisionblock}
Given heterogeneous e-GPUs and e-NPUs with different computing capabilities and available memory capacities, \attname unifies them into a single pipeline for collaborative LLM fine-tuning. 
The e-GPUs compute first-order gradients through backward propagation, while the e-NPUs estimate gradients through forward-only zeroth-order optimization. 
Their trainable parameters are denoted by $\theta=(\theta_N,\theta_G)$, where $\theta_N$ and $\theta_G$ correspond to the e-NPUs and e-GPUs, respectively.

These two optimization modes determine the accelerator order. Computing first-order gradients of the full-model loss requires a continuous backward path from the output to each e-GPU stage. An e-NPU on this path would need to propagate activation gradients, violating its forward-only execution. 
Accordingly, HybridOP places all e-NPUs at the pipeline head and all e-GPUs at the tail, assigning the model prefix and suffix to them, respectively. 

Figure 3 illustrates the resulting workflow. At iteration $t$, consider a micro-batch $b_m\in\mathcal B_t$. First, all stages perform an unperturbed forward pass to obtain its base loss (blue arrows). The e-GPUs backpropagate this loss to compute their first-order gradients (orange arrows), while the e-NPUs perturb their trainable parameters and begin forward estimation (green arrows). Each perturbed forward also traverses the e-GPUs, with $\theta_G$ held fixed, to evaluate the full-model loss. The last e-GPU computes the finite-difference quotient relative to the matching base loss and returns this scalar to the e-NPUs, which multiply it by the corresponding perturbation vector. For $\mathcal B_t=\{b_1,\ldots,b_M\}$ and $Q$ perturbation directions per micro-batch, averaging these estimates gives
\begingroup\thinmuskip=1.5mu\medmuskip=1.5mu\thickmuskip=1.5mu
\begin{equation}
G_t=\frac{1}{MQ}\sum_{m=1}^{M}\sum_{q=1}^{Q}\frac{\mathcal L(\theta_{N,t}+\mu z_{m,q},\theta_{G,t};b_m)
       -\mathcal L(\theta_t;b_m)}{\mu}\,z_{m,q},
\end{equation}
\endgroup
where $z_{m,q}$ is the $q$-th independently sampled perturbation direction for micro-batch $b_m$.

Implementing this hybrid pipeline efficiently requires addressing two challenges: 

(1) \emph{How to partition LLM layers across heterogeneous accelerators to minimize the execution latency?}

(2) \emph{How to fully exploit the computational capabilities of e-NPUs without prolonging pipeline execution?}

To address these challenges, we first model the distinct computation and communication costs of unperturbed forward/backward computation and perturbed forward passes (Sec.III-B). 
Based on this model, the heterogeneity-aware layer partition planner jointly searches the e-NPU/e-GPU layer boundary and the bottleneck thresholds for forward/backward training and perturbed forward passes, using two dynamic programs to efficiently find the optimal layer allocation that minimizes estimated iteration time (Sec. III-C; Fig.\ref{fig:overview_design}).
Furthermore, \attname designes zeroth-order early-exit fine-tuning (Sec.III-D), which uses a frozen output head on the last e-NPU to evaluate additional perturbations during otherwise idle intervals. 
These additional estimates supplement the full-model estimates to improve the computation utilization and fine-tuning stabilization.

\begin{figure}[t]
\revisioncolor
\centering
\includegraphics[width=\linewidth]{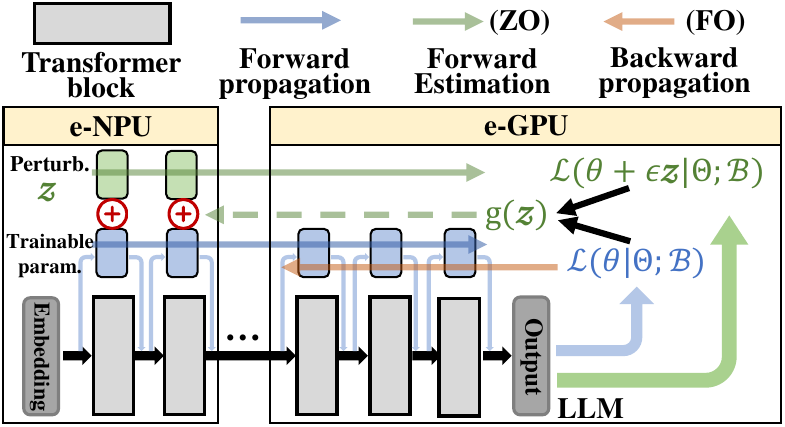}
\caption{Fusing zeroth-order optimization and first-order optimization within a single pipeline.}
\label{fig:fine_tuning_modes}
\end{figure}

\begin{figure*}[t]
\centering
\includegraphics[width=0.95\linewidth]{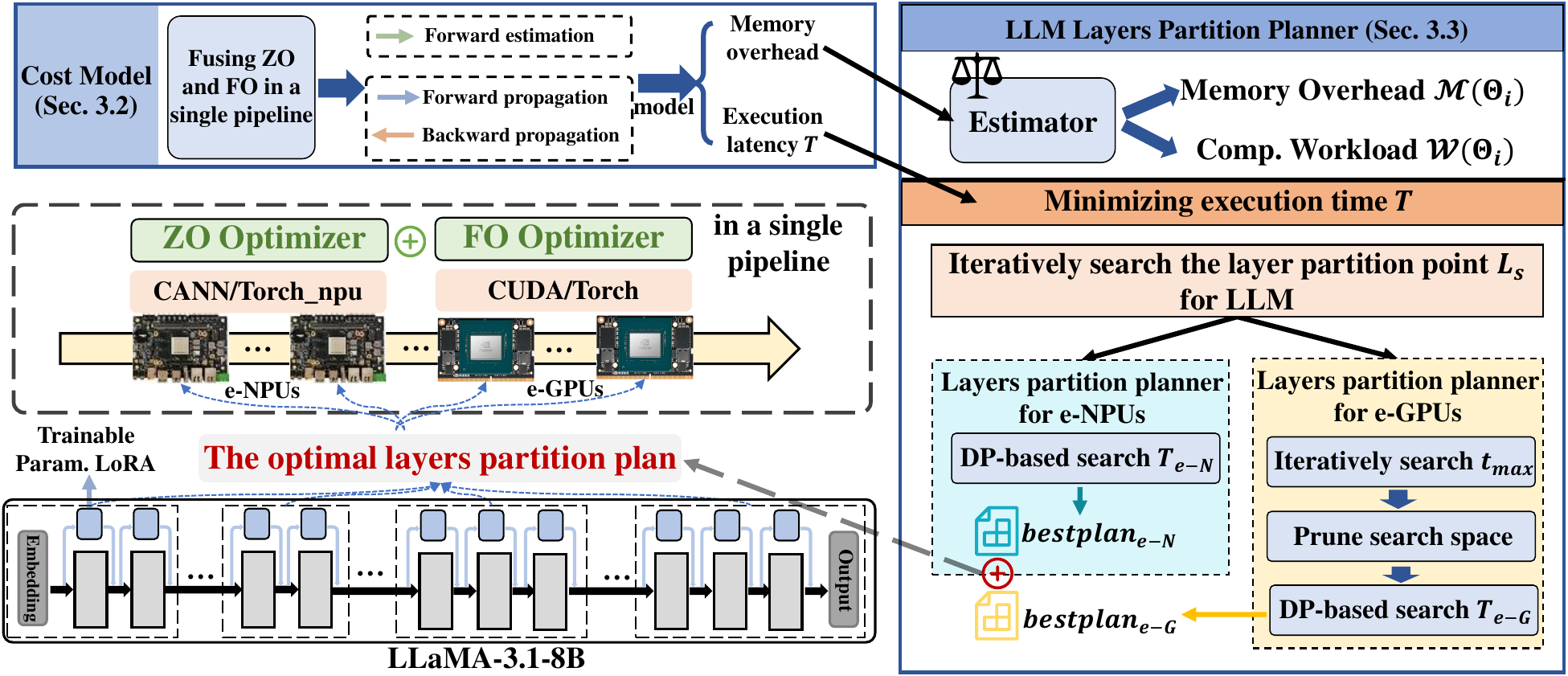}
\caption{System overview of \attname, which is a hybrid optimization pipeline parallelism unifying the e-NPUs and e-GPUs for efficient LLMs fine-tuning, mainly including the zeroth-order optimization and first-order optimization fusion, cost models construction, and heterogeneity-aware LLM layers partition planner.}
\label{fig:overview_design}
\end{figure*}

\subsection{Cost Model: Execution Latency and Memory Overhead}
\label{sec:placement}
With e-NPUs at the pipeline head and e-GPUs at the tail, we model the execution latency and memory required by a layer partition. Let $\mathcal{D}_{e\text{-}N}$ and $\mathcal{D}_{e\text{-}G}$ denote the two device groups, with $N=|\mathcal{D}_{e\text{-}N}\cup\mathcal{D}_{e\text{-}G}|$ devices indexed in pipeline order. 
Device $i$ executes submodel $\Theta_i$ comprising the nonempty layer interval $[k_{i-1}+1,k_i]$, where $k_0=0$ and $k_N=K$. 
Each mini-batch contains $M$ micro-batches, with $Q$ full-model perturbation directions per micro-batch. 
We denote forward and backward times by $f_i$ and $b_i$, respectively, and use the same $f_i$ to approximate unperturbed and perturbed forward computation.

\noindent\textbf{Execution latency.}
GPipe~\cite{huang2019gpipe} completes the forward passes of all $M$ micro-batches before their backward passes. With fixed stage times and communication omitted, its execution time is
\begin{equation}
\begin{aligned}
T_{\rm GPipe}=\sum_{i=1}^{N}(f_i+b_i)+(M-1)\left(\max_{1\leq i\leq N}f_i
+\max_{1\leq i\leq N}b_i\right).
\end{aligned}
\label{eq:t_gpipe}
\end{equation}
The first item accounts for the first forward traversal and the final backward traversal; the remaining term accounts for the other $M-1$ micro-batches. 
When e-NPUs participate in GPipe, their backward computation can limit pipeline throughput. A e-GPU-only pipeline avoids slow e-NPU backward computation but assigns more layers to each e-GPU, increasing computation time and memory usage. At a fixed micro-batch shape, memory limits may require splitting a mini-batch into smaller fill--drain groups. Longer stage times and repeated filling and draining can increase bubble overhead, offsetting the throughput benefit of excluding e-NPUs.

In \attname, every device performs $M(1+Q)$ forward passes, and each e-GPU additionally performs $M$ backward passes. We model the unperturbed forward/backward computation and the additional perturbed forward passes separately:
\begin{equation}
\begin{split}
\widehat T_{\mathrm{HybridOP}}=\sum_{i\in\mathcal{D}_{e\text{-}N}}f_i
+\sum_{i\in\mathcal{D}_{e\text{-}G}}(f_i+b_i)+(M-1)h+MQp,
\end{split}
\label{eq:t_hybridop}
\end{equation}
where $h=\max\{\max_{i\in\mathcal{D}_{e\text{-}N}}f_i, \max_{i\in\mathcal{D}_{e\text{-}G}}(f_i+b_i)\}$ is the maximum computation time per unperturbed micro-batch across all stages,
counting only forward propagation on e-NPUs and both forward
and backward propagation on e-GPUs. Similarly, $p=\max_i f_i$ is the maximum forward-pass time across all stages.
The first two sums represent the computation along one full-model forward pass and the corresponding e-GPU backward pass. The terms $(M-1)h$ and $MQp$ estimate the additional time for the remaining $M-1$ unperturbed micro-batches and the $MQ$ full-model perturbed forward passes, respectively. This estimate captures the trade-off between eliminating e-NPU backward computation and adding forward passes for gradient estimation. It accounts for unperturbed and perturbed computation separately, without explicitly tracking their detailed overlap across devices.

Figure~\ref{fig:head_schedule} compares the three schedules using a common time unit $t$ and four micro-batches. In the mixed-device GPipe case, all stages have $f_i=t$, while $b_i=5t$ on e-NPUs and $b_i=2t$ on e-GPUs, yielding $36t$. The e-GPU-only case doubles each e-GPU's layer workload, giving $(f_i,b_i)=(2t,4t)$. Its memory limit admits two micro-batches per group, so two groups take $36t$, compared with $30t$ if all four could fit in one group. In \attname, unperturbed and perturbed forwards both take $t$ per stage, and only e-GPUs perform backward propagation of duration $2t$. With $Q=1$, the illustrated schedule completes in $21t$, matching Eq.~\eqref{eq:t_hybridop} with $h=3t$ and $p=t$. The e-NPUs start perturbed forwards after their own unperturbed work, overlapping subsequent e-GPU computation.

\begin{figure}[t]
\revisioncolor\centering
\begin{subfigure}[t]{1.0\linewidth}
  \centering
  \includegraphics[width=\linewidth]{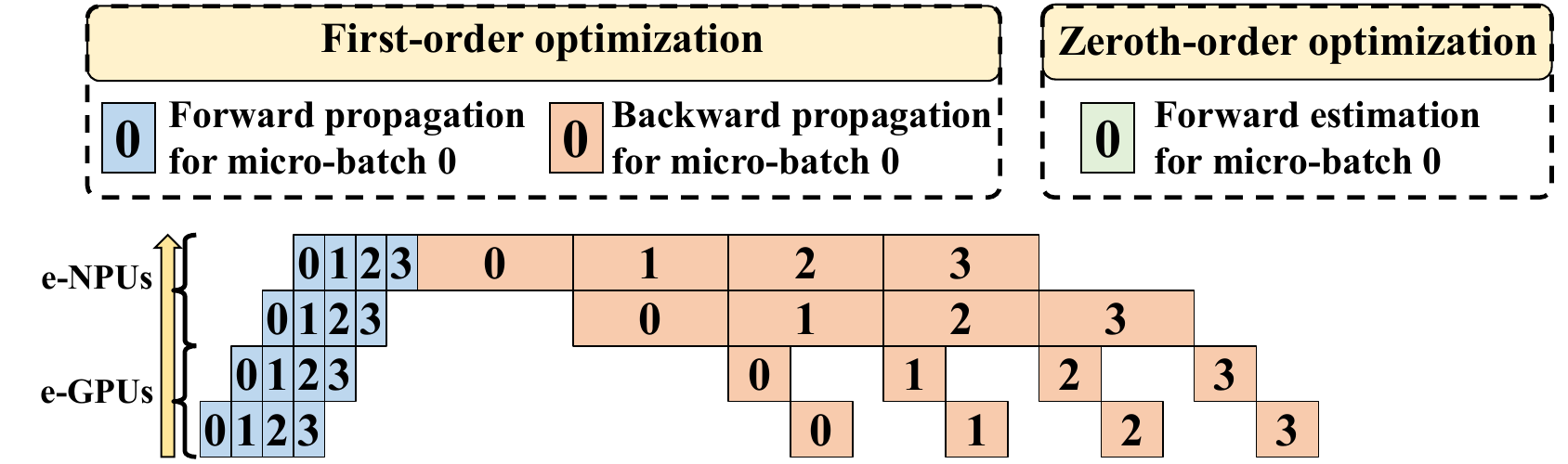}
  \subcaption{\rev{GPipe with e-NPUs and e-GPUs.}}
  \label{fig:traditional_hetero_pipeline}
\end{subfigure}
\begin{subfigure}[t]{1.0\linewidth}
  \centering
  \includegraphics[width=\linewidth]{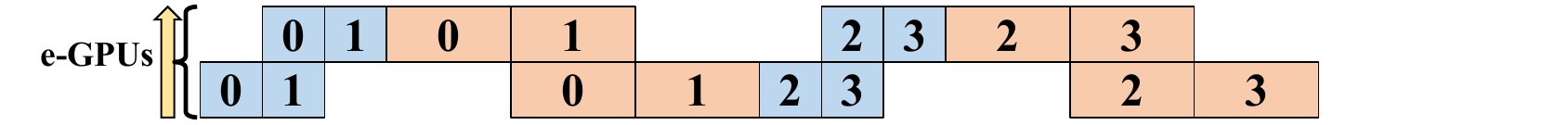}
  \subcaption{\rev{GPipe with only e-GPUs.}}
  \label{fig:gpipe_onlygpu}
\end{subfigure}
\begin{subfigure}[t]{1.0\linewidth}
  \centering
  \includegraphics[width=\linewidth]{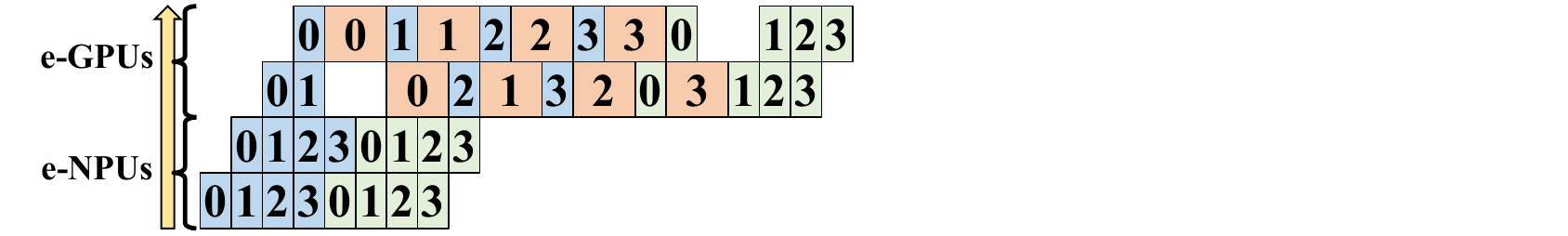}
  \subcaption{\rev{\attname with e-NPUs and e-GPUs.}}
  \label{fig:place_pre_pipeline}
\end{subfigure}
\caption{Illustrative execution schedules of GPipe and \attname. 
The e-GPU-only GPipe processes four micro-batches in two groups of two due to the memory limit. 
All three schedules use the same horizontal time scale; 
\attname overlaps e-NPU perturbed forwards with e-GPU computation.
}
\label{fig:head_schedule}
\end{figure}

\noindent\textbf{Communication.}
Asynchronous transfers allow communication for one micro-batch to overlap computation for another~\cite{chen2025confidant,ouyang2024pluto}. 
Let $A_{i-1}$ and $A_i$ denote the activation payloads at the input and output boundaries of stage $i$, and let $D_{i-1}$ and $D_i$ denote the corresponding reverse-gradient payloads. Reverse gradients are transmitted only between e-GPUs, and missing external edges have zero payload. Let $R_i^{\rm tx}$ and $R_i^{\rm rx}$ be the effective transmit and receive rates. With independent transmit and receive service, the demands are $\ell_i^C=\max\{(A_i+D_{i-1})/R_i^{\rm tx},(A_{i-1}+D_i)/R_i^{\rm rx}\}$ and $\ell_i^P=\max\{A_i/R_i^{\rm tx},A_{i-1}/R_i^{\rm rx}\}$. Messages sharing a direction are summed. Equation~\eqref{eq:t_hybridop} then uses $h=\max\{\max_{i\in\mathcal{D}_{e\text{-}N}}f_i,\max_{i\in\mathcal{D}_{e\text{-}G}}(f_i+b_i),\max_i\ell_i^C\}$ and $p=\max\{\max_i f_i,\max_i\ell_i^P\}$. 
These maxima capture asynchronous overlap at the service level; tighter link limits enter the corresponding communication demand. 
When the device order and the amount of data transferred between adjacent devices remain unchanged, the one-time communication cost is the same for all layer partitions. 
Communication during repeated forward and backward passes remains included in $h$ and $p$, because it can take longer than computation and thus determine the time required per micro-batch.

\noindent\textbf{Memory overhead.}
Let $P_i$ and $U_i$ denote the full-model-parameter count and trainable-parameter count of stage $i$. Its model and update states occupy $\mathcal S_i=\lambda_1P_i+(\lambda_2+\lambda_3)U_i$, where the coefficients specify bytes per model parameter, gradient or gradient-estimate accumulator, and optimizer state, respectively. 
Let $\mathcal A_i$ be the activation memory retained for the backward pass of one unperturbed micro-batch. 
GPipe retains activations for all $M$ micro-batches before backward propagation, giving $\mathcal M_i^{\rm GPipe}=\mathcal S_i+M\mathcal A_i$. In the e-GPU-only case, larger layer partitions increase both terms, which can force a smaller micro-batch group under the same device memory budget.

In \attname, e-NPUs retain no activations for backward propagation, and perturbed forwards on e-GPUs do not retain backward graphs. Under the e-GPU one-forward-one-backward (1F1B) schedule, the memory requirement is
\begin{equation}
\overline{\mathcal M}_i=\mathcal S_i+n_i\mathcal A_i\leq m_i,
\label{eq:peak_memory}
\end{equation}
where $m_i$ is the available memory of accelerator $i$,
$n_i=0$ for $i\in\mathcal{D}_{e\text{-}N}$, and
$n_i=\min\{M,N-i+1\}$ for $i\in\mathcal{D}_{e\text{-}G}$.
Compared with GPipe under the same layer partition, \attname reduces retained backward-activation memory footprint by $M\mathcal A_i$ on an e-NPU and $(M-n_i)\mathcal A_i$ on an e-GPU.


\begin{algorithm}[t]
\revisioncolor\small
\caption{Joint Boundary and Time-Limit Search}
\label{alg:planner}
\SetKwInput{Input}{Input}\SetKwInput{Output}{Output}
\Input{Ordered e-NPUs/e-GPUs, $K,M,Q$, available memory
$\{m_i\}$, and stored interval estimates.}
\Output{Minimum modeled iteration time and layer partition,
or infeasible.}
$\Phi_{\rm best}\gets+\infty$; $\Pi_{\rm best}\gets\varnothing$\;
\For{$s\gets|\mathcal{D}_{e\text{-}N}|$ \KwTo $K-|\mathcal{D}_{e\text{-}G}|$}{
  Form $\mathcal I_i(s)$, $\mathcal H_s^C$, and $\mathcal H_s^P$\;
  \ForEach{$(h,p)\in\mathcal H_s^C\times\mathcal H_s^P$ with $p\leq h$}{
    $(v_N,\Pi_N)\gets\textbf{e-NPU-DP}(s,h,p)$ (Alg.~\ref{alg:zo_dp})\;
    \lIf{$v_N=+\infty$}{\textbf{continue}}
    $(v_G,\Pi_G)\gets\textbf{e-GPU-DP}(s,h,p)$ (Alg.~\ref{alg:fo_dp})\;
    \lIf{$v_G=+\infty$}{\textbf{continue}}
    $\Phi\gets v_N+v_G+(M-1)h+MQp$\;
    \If{$\Phi<\Phi_{\rm best}$}{
      $\Phi_{\rm best}\gets\Phi$; $\Pi_{\rm best}\gets\Pi_N\Vert\Pi_G$\;
    }
  }
}
Return $(\Phi_{\rm best},\Pi_{\rm best})$;
\end{algorithm}

\subsection{LLM Layer Partition Planner}
\label{sec:planner}
Layer partitioning in \attname must account for both unperturbed forward propagation with e-GPU backward propagation and the perturbed forward passes repeated $MQ$ times. Assigning more layers to e-NPUs reduces e-GPU backward work, but can lengthen the forward passes needed for every perturbation query. Balancing forward-plus-backward times alone therefore need not minimize iteration time. Our planner jointly searches the e-NPU/e-GPU layer boundary and the two maximum-time terms in Eq.~\eqref{eq:t_hybridop}, using separate e-NPU and e-GPU dynamic programs to find the best layer allocation for each choice.

For fixed device order, $M$, and $Q$, let $\boldsymbol k=(k_0,\ldots,k_N)$ denote the layer boundaries, with $s=k_{|\mathcal{D}_{e\text{-}N}|}$ separating the e-NPU and e-GPU submodels.
The complete optimization problem is
\begin{equation}
\begin{split}
\min_{\boldsymbol k}\quad
&\sum_{i\in\mathcal{D}_{e\text{-}N}}f_i
+\sum_{i\in\mathcal{D}_{e\text{-}G}}(f_i+b_i)+(M-1)h+MQp\\
\text{s.t.}\quad
&0=k_0<k_1<\cdots<k_N=K,\quad k_i\in\mathbb Z,\\
&\lambda_1P_i+(\lambda_2+\lambda_3)U_i+n_i\mathcal A_i\leq m_i,\quad i=1,\ldots,N.
\end{split}
\raisetag{27pt}
\label{eq:optimization}
\end{equation}
Here $h=\max\{\max_{i\in\mathcal{D}_{e\text{-}N}}f_i,\allowbreak
\max_{i\in\mathcal{D}_{e\text{-}G}}(f_i+b_i),\allowbreak\max_i\ell_i^C\}$
and $p=\max\{\max_i f_i,\max_i\ell_i^P\}$ are the maximum computation
or communication times across devices for an unperturbed micro-batch
and a perturbed forward pass, respectively. All terms are evaluated
for layers $[k_{i-1}+1,k_i]$ on device $i$, with $n_i$ defined in
Eq.~\eqref{eq:peak_memory}. The constraints ensure that every device
receives a nonempty consecutive layer interval within its memory limit.

\noindent\textbf{Estimator.}
To quickly determine the execution latency for any given partition plans, the estimator supplies computation times, communication times, and memory requirements for each device and candidate layer interval. 
For computation, we sum the forward workloads of the assigned layers, $\mathcal W(\Theta_i)=\sum_{k=k_{i-1}+1}^{k_i}\mathcal W(L_k)$. 
Dividing this workload by the device's measured forward computing capability gives $f_i$. On e-GPUs, backward workloads and separately measured backward computing capability give $b_i$. 

For memory, $P_i$ and $U_i$ are counted from the assigned parameters, and $\lambda_1,\lambda_2,\lambda_3$ follow their storage formats and optimizer states. The frozen output-head copy is included in $P_i$ on the last e-NPU. 
We estimate $\mathcal A_i$ by fitting the activation memory measured for representative layer intervals against their model-parameter counts. 
Together with $n_i$, these quantities give the memory estimate in Eq.~\eqref{eq:peak_memory}. 
Communication times $\ell_i^C$ and $\ell_i^P$ are calculated from the boundary tensor sizes and measured communication rates as in Sec.~\ref{sec:placement}. 
The planner reuses these estimates to evaluate candidate partitions without executing each complete partition.

\noindent\textbf{Joint boundary and time-limit search.}
There are $\binom{K-1}{N-1}$ possible consecutive layer partitions. Rather than enumerate them, we search $s\in\{|\mathcal{D}_{e\text{-}N}|,\ldots, K-|\mathcal{D}_{e\text{-}G}|\}$ and two time limits $(h,p)$.
Fixing $s$ alone is insufficient: a stage in either device group can determine the maximum times in the objective. During the search, $h$ bounds the stage times for unperturbed forward propagation and e-GPU backward propagation, including communication; $p$ bounds the stage times for perturbed forward propagation, also including communication.
Every selected interval must satisfy
\begin{equation}
\begin{aligned}
\ell_i^C(k_{i-1},k_i)&\leq h, &&i=1,\ldots,N,\\
\ell_i^P(k_{i-1},k_i)&\leq p, &&i=1,\ldots,N,\\
f_i(\Theta_i)+b_i(\Theta_i)&\leq h,
&&i\in\mathcal{D}_{e\text{-}G},\\
f_i(\Theta_i)&\leq p, &&i=1,\ldots,N.
\end{aligned}
\label{eq:planner_resource_constraints}
\end{equation}
Only $p\leq h$ needs to be considered, since $b_i\geq0$ and $\ell_i^P\leq\ell_i^C$; hence $f_i\leq p$ also ensures $f_i\leq h$ on e-NPUs.

Once $(s,h,p)$ is fixed, $(M-1)h+MQp$ is constant. The remaining objective is the sum of e-NPU forward times and e-GPU forward-plus-backward times. With fixed transmit/receive rates, each memory and time constraint can be checked using only the device and its assigned layer interval. The two device groups can therefore be optimized independently under the same $(h,p)$, without discarding the cost of repeated perturbation queries. The last e-NPU and first e-GPU both check communication at the fixed layer boundary $s$.

The time limits are drawn from a finite set of interval estimates. For each $s$, let $\mathcal I_i(s)$ contain the memory-feasible intervals on device $i$ within layers $1{:}s$ for e-NPUs or $s+1{:}K$ for e-GPUs. Each interval must leave at least one layer for every earlier and later device in its group. The first device starts at layer $1$ or $s+1$, and the last ends at layer $s$ or $K$, respectively. These conditions identify eligible intervals; the DPs then determine whether they can form a complete feasible partition. We form $\mathcal H_s^C$ from the distinct e-NPU forward times, e-GPU forward-plus-backward times, and $\ell_i^C$ values over these intervals, and $\mathcal H_s^P$ from all devices' forward times and $\ell_i^P$ values. Every feasible partition's maximum times occur in these sets, so no time-step discretization is required. 
Even when communication times do not change with the layer cuts, the largest forward time and largest forward-plus-backward time can occur on different devices; the general search therefore retains both time limits.

\noindent\textbf{Layer allocation by dynamic programming.}
For fixed $(s,h,p)$, let $D_N^{h,p}(i,k)$ be the minimum sum of forward times when the first $i$ e-NPUs cover layers $1{:}k$. An interval ending at $k$ starts after a previous boundary $t$, giving
\begin{equation}
D_N^{h,p}(i,k)=\min_t\bigl\{
D_N^{h,p}(i-1,t)+f_i(t+1,k)\bigr\}.
\label{eq:dp_zeroth}
\end{equation}
Only intervals that satisfy the memory and time limits are considered. The range $i-1\leq t<k\leq s-(|\mathcal{D}_{e\text{-}N}|-i)$ leaves at least one layer for each remaining e-NPU. Algorithm~\ref{alg:zo_dp} gives the interval checks, table updates, and reconstruction for the e-NPU allocation. 

\begin{algorithm}[t]
\revisioncolor\small
\caption{\textbf{e-NPU-DP}: Layer Partitioning for \mbox{e-NPUs}}
\label{alg:zo_dp}
\SetKwInput{Input}{Input}\SetKwInput{Output}{Output}
\Input{Split $s$, time limits $(h,p)$, and stored computation, communication, and memory estimates.}
\Output{Minimum forward-time sum and its ordered device intervals.}
$D_N\gets+\infty$; $\operatorname{pred}_N\gets-1$; $D_N(0,0)\gets0$\;
\For{$i\gets1$ \KwTo $|\mathcal{D}_{e\text{-}N}|$}{
  \For{$k\gets i$ \KwTo $s-(|\mathcal{D}_{e\text{-}N}|-i)$}{
    \For{$t\gets i-1$ \KwTo $k-1$}{
      \lIf{$D_N(i-1,t)=+\infty$}{\textbf{continue}}
      \If{$\overline{\mathcal M}_i(t+1,k)>m_i$ or $f_i(t+1,k)>p$ or
      $\ell_i^C(t,k)>h$ or $\ell_i^P(t,k)>p$}{
        \textbf{continue}\;
      }
      $v\gets D_N(i-1,t)+f_i(t+1,k)$\;
      \If{$v<D_N(i,k)$}{
        $D_N(i,k)\gets v$; $\operatorname{pred}_N(i,k)\gets t$\;
      }
    }
  }
}
\lIf{$D_N(|\mathcal{D}_{e\text{-}N}|,s)=+\infty$}{return $(+\infty,\varnothing)$}
$(i,k)\gets(|\mathcal{D}_{e\text{-}N}|,s)$; $\Pi_N\gets[\,]$\;
\While{$i>0$}{
  $t\gets\operatorname{pred}_N(i,k)$\;
  Prepend $(i,[t+1,k])$ to $\Pi_N$\;
  $(i,k)\gets(i-1,t)$\;
}
Return $(D_N(|\mathcal{D}_{e\text{-}N}|,s),\Pi_N)$\;
\end{algorithm}

For the e-GPU suffix, use layer indices relative to $s$. Let $D_G^{h,p}(j,k)$ be the minimum sum of forward and backward times when the first $j$ e-GPUs cover layers $s+1{:}s+k$. Writing $i=|\mathcal{D}_{e\text{-}N}|+j$ for the global device index,
\begin{equation}
\begin{split}
D_G^{h,p}(j,k)=\min_t\bigl\{&D_G^{h,p}(j-1,t)+f_i(s+t+1,s+k)\\
&+b_i(s+t+1,s+k)\bigr\}.
\end{split}
\raisetag{12pt}
\label{eq:dp_first}
\end{equation}
Here $j-1\leq t<k\leq K-s-(|\mathcal{D}_{e\text{-}G}|-j)$, and the same memory and time checks apply to the global interval $[s+t+1,s+k]$. Both tables start with $D_N^{h,p}(0,0)=D_G^{h,p}(0,0)=0$ and all other entries equal to $+\infty$.
Infeasible states remain $+\infty$. Thus the e-NPU recurrence charges only forward computation, while the e-GPU recurrence charges forward and backward computation and enforces both $f_i\leq p$ and $f_i+b_i\leq h$. Algorithm~\ref{alg:fo_dp} gives the e-GPU procedure.

\begin{algorithm}[t]
\revisioncolor\small
\caption{\textbf{e-GPU-DP}: Layer Partitioning for \mbox{e-GPUs}}
\label{alg:fo_dp}
\SetKwInput{Input}{Input}\SetKwInput{Output}{Output}
\Input{Split $s$, time limits $(h,p)$, and stored computation, communication, and memory estimates.}
\Output{Minimum forward-plus-backward sum and its ordered device intervals.}
$D_G\gets+\infty$; $\operatorname{pred}_G\gets-1$;
$D_G(0,0)\gets0$\;
\For{$j\gets1$ \KwTo $|\mathcal{D}_{e\text{-}G}|$}{
  $i\gets |\mathcal{D}_{e\text{-}N}|+j$\;
  \For{$k\gets j$ \KwTo $K-s-(|\mathcal{D}_{e\text{-}G}|-j)$}{
    \For{$t\gets j-1$ \KwTo $k-1$}{
      \lIf{$D_G(j-1,t)=+\infty$}{\textbf{continue}}
      $(a,r)\gets(s+t+1,s+k)$; $c\gets f_i(a,r)+b_i(a,r)$\;
      \If{$\overline{\mathcal M}_i(a,r)>m_i$ or $c>h$ or
      $\ell_i^C(a-1,r)>h$ or $\ell_i^P(a-1,r)>p$}{
        \textbf{continue}\;
      }
      \lIf{$f_i(a,r)>p$}{\textbf{continue}}
      $v\gets D_G(j-1,t)+c$\;
      \If{$v<D_G(j,k)$}{
        $D_G(j,k)\gets v$; $\operatorname{pred}_G(j,k)\gets t$\;
      }
    }
  }
}
\lIf{$D_G(|\mathcal{D}_{e\text{-}G}|,K-s)=+\infty$}{return $(+\infty,\varnothing)$}
$(j,k)\gets(|\mathcal{D}_{e\text{-}G}|,K-s)$; $\Pi_G\gets[\,]$\;
\While{$j>0$}{
  $t\gets\operatorname{pred}_G(j,k)$\;
  Prepend $(|\mathcal{D}_{e\text{-}N}|+j,[s+t+1,s+k])$ to $\Pi_G$\;
  $(j,k)\gets(j-1,t)$\;
}
Return $(D_G(|\mathcal{D}_{e\text{-}G}|,K-s),\Pi_G)$\;
\end{algorithm}

Let $v_N=D_N^{h,p}(|\mathcal{D}_{e\text{-}N}|,s)$ and
$v_G=D_G^{h,p}(|\mathcal{D}_{e\text{-}G}|,K-s)$ be the two
terminal values. Their candidate score is
\begin{equation}
\Phi(s,h,p)=v_N+v_G+(M-1)h+MQp.
\label{eq:comm_dp_total}
\end{equation}
A chosen limit can exceed the maximum time of the returned partition, so $\Phi$ is an upper bound on that partition's modeled cost, not a separately predicted execution time. Algorithm~\ref{alg:planner} selects the smallest score. 
At each DP update, the minimizing previous boundary is saved. Following these boundaries from the terminal entries recovers the two ordered allocations; the e-GPU procedure converts its local indices back to global layer indices. The notation $\Pi_N\Vert\Pi_G$ denotes their concatenation.

\noindent\textbf{Optimality.}
For fixed $(s,h,p)$, the two DPs find the minimum computation-time sums for the e-NPU and e-GPU assignments. The search includes every feasible partition's split and corresponding maximum times, including those of an optimal partition. At that choice, the candidate score cannot exceed the optimal modeled cost, while every returned partition has a modeled cost no greater than its score. Thus, selecting the smallest score yields an optimal partition for Eq.~\eqref{eq:optimization} under the fixed device order.

\noindent\textbf{Complexity Analysis.}
Each fixed $(s,h,p)$ requires $O(|\mathcal{D}_{e\text{-}N}|s^2)$ time for the e-NPU DP and $O(|\mathcal{D}_{e\text{-}G}|(K-s)^2)$ time for the e-GPU DP.
Summing over all splits and candidate time-limit pairs gives the DP-search time
\begin{equation}
\sum_{s=|\mathcal{D}_{e\text{-}N}|}^{K-|\mathcal{D}_{e\text{-}G}|}
O\!\Bigl(|\mathcal H_s^C|\,|\mathcal H_s^P|\cdot\bigl[|\mathcal{D}_{e\text{-}N}|s^2+
|\mathcal{D}_{e\text{-}G}|(K-s)^2\bigr]\Bigr).
\label{eq:planner_complexity}
\end{equation}
For each e-NPU/e-GPU layer split, we combine the values in $\mathcal H_s^C$ and $\mathcal H_s^P$ to form the possible combinations of $h$ and $p$. Combinations with $p>h$ are discarded, and if no feasible e-NPU layer allocation exists, the corresponding combination is skipped without running the e-GPU-DP. Each set contains at most $O(NK^2)$ distinct values, since the values are obtained from all feasible device-layer intervals. Constructing and sorting the two sets takes an additional $O(NK^2\log(NK))$ time for each e-NPU/e-GPU split.

\begin{figure}[t]
\centering
\includegraphics[width=\linewidth]{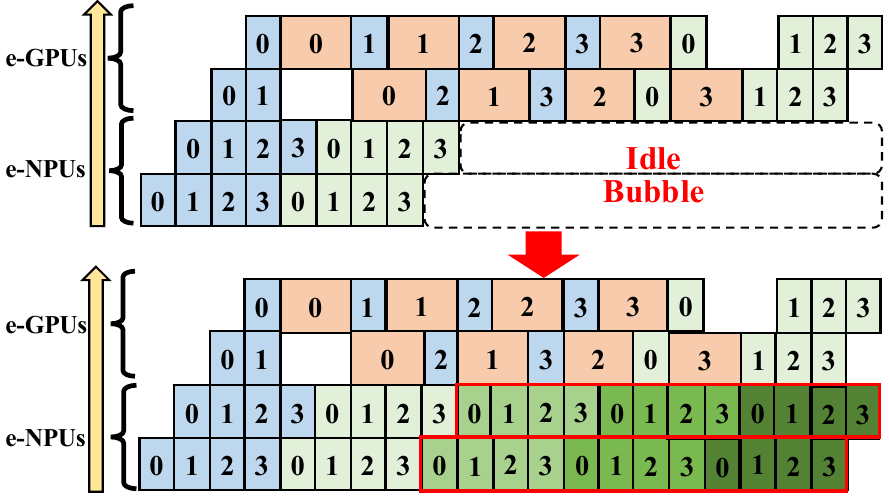}
\caption{\attname with zeroth-order early-exit fine-tuning}
\label{fig:early_exit}
\end{figure}

\subsection{Zeroth-order Early-exit Fine-tuning}
\label{sec:early_feature}
Even with the planned layer allocation, e-NPUs can finish their full-model forward passes while e-GPUs are still performing backward computation and evaluating perturbed losses. Increasing $Q$ to keep the e-NPUs busy would also increase e-GPU work and could lengthen the iteration. We therefore design zeroth-order early-exit fine-tuning to improve both computation utilization and fine-tuning stabilization within the remaining e-NPU time, as illustrated in Fig.~\ref{fig:early_exit}. 

We place an early-exit head~\cite{chen2024ee,elhoushi2024layerskip} on the last e-NPU to compute the loss $\mathcal L'(\theta_N;\mathcal B)$ after traversing all e-NPU layers, without executing the e-GPU layers. The head is a frozen copy of the full model's pretrained output head and introduces no additional trainable parameters. We obtain additional gradient estimates by perturbing only the e-NPU-side LoRA parameters and evaluating this loss through forward passes.

As shown in Fig.~\ref{fig:early_exit}, each e-NPU begins early-exit forward passes after completing its part of the full-model perturbed forwards. Micro-batches are processed successively under one perturbation direction before switching to the next, with each stage using the direction assigned to its current micro-batch. When the last e-GPU finishes its final full-model perturbed forward, it signals the first e-NPU to stop injecting micro-batches for early-exit computation. Only completed forward passes whose scalar feedback is available before the parameter update contribute to gradient estimation. 
A direction can therefore contribute through a subset of the mini-batch, allowing the additional computation to adapt to the available idle time.

Let $\mathcal B'_{t,q}\subseteq\mathcal B_t$ denote the contributing micro-batches for direction $q$, and let $Q'_t$ be the number of directions with at least one such micro-batch. For $Q'_t>0$, the early-exit gradient estimate is
\begin{equation}
H_t=\frac{1}{Q'_t}\sum_{q=1}^{Q'_t}
\frac{\mathcal L'(\theta_{N,t}+\nu w_q;\mathcal B'_{t,q})
     -\mathcal L'(\theta_{N,t};\mathcal B'_{t,q})}{\nu}\,w_q,
\label{eq:early_zeroth}
\end{equation}
where $w_q\sim\mathcal N(0,I_d)$ are independently sampled directions, $d=\dim(\theta_N)$, and $\nu>0$ is the perturbation scale. Each finite-difference pair uses the same early-exit head, micro-batches, loss weights, and model-side randomness, with $\theta_{N,t}$ as the reference parameters. The unperturbed loss of each micro-batch is reused across directions.

We retain the full-model estimate $G_t$ and add $H_t$ to the e-NPU update, while leaving the e-GPU gradient unchanged:
\begin{equation}
g_{N,t}=G_t+H_t,\qquad
g_{G,t}=\nabla_{\theta_G}\mathcal L(\theta_t;\mathcal B_t).
\label{eq:early_combined}
\end{equation}
Since $\mathcal L'$ depends only on $\theta_N$, the additional estimate affects only the e-NPU update. 
By exploiting otherwise idle e-NPU time, \attname obtains additional early-exit gradient estimates without prolonging the execution latency. These estimates can improve fine-tuning stability and shorten the time to target performance. Section~\ref{sec:convergence} establishes convergence of the combined update, while Section~\ref{subsec:ablation_study} demonstrates the improvements in device utilization and training time.

\subsection{Convergence Analysis}
\label{sec:convergence}
For a fixed early-exit position and frozen output head, the full-model and early-exit losses define the expected objective
\begin{equation}
J(\theta)=\mathbb E_{\mathcal B}
\bigl[\mathcal L(\theta;\mathcal B)+\mathcal L'(\theta_N;\mathcal B)\bigr].
\label{eq:joint_objective}
\end{equation}
For the convergence analysis, we consider $\theta_{t+1}=\theta_t-\eta g_t$, where $g_t=(g_{N,t},g_{G,t})$ combines the e-NPU gradient estimates and e-GPU backpropagation gradients defined in Eq.~\eqref{eq:early_combined}.

\begin{theorem}[Convergence of the \attname parallelism]
\label{thm:hybrid_convergence}
Assume $J\geq J_*$ and the smoothness, sampling, and moment conditions in Appendix~\ref{appendix:convergence} hold, with smoothness constant $S$. For $Q\geq1$, $Q'_t\geq Q'\geq1$, and a constant step size $0<\eta\leq1/S$, the above iterates satisfy
\begin{equation}
\frac1T\sum_{t=0}^{T-1}\mathbb E\|\nabla J(\theta_t)\|^2
\leq\frac{2[J(\theta_0)-J_*]}{\eta T}+\beta^2+S\eta V,
\label{eq:hybrid_convergence}
\end{equation}
where $\beta$ and $V$ bound the finite-difference bias and gradient-estimator variance, respectively, as defined in Eq.~\eqref{eq:conv_constants}.
\end{theorem}

For fixed $d,M,Q,Q'$ and uniform moment bounds, choosing $\eta=\Theta(T^{-1/2})$ and $d\mu^2,d\nu^2=O(T^{-1/2})$ yields an $O(T^{-1/2})$ convergence rate to stationarity of $J$. The perturbation radii $\mu$ and $\nu$ control finite-difference bias, while averaging more directions reduces direction-sampling variance. In particular, the early-exit direction-variance bound scales as $1/Q'$, relating additional perturbations during idle e-NPU time to more precise early-exit gradient estimates. Appendix~\ref{appendix:convergence} provides the complete proof.

\end{revisionblock}

\begin{table}[t]
\caption{Detailed resources of the diverse edge devices}
\label{tab:clients-variants}
\centering
\renewcommand{\arraystretch}{1.2}
\footnotesize
\setlength{\tabcolsep}{2pt}
\begin{tabular}{@{}lcccc@{}}
\toprule
{Type}&\makecell{Avail.\\Memory}&\makecell{AI Perform.\\for ZO}&\makecell{AI Perform.\\for FO}&{Power} \\
\midrule
Atlas 200I DK A2 &8.5GB  &20TOPS &2.4 TOPs &9.5W\\ 
Jetson Xavier NX &14.1GB &21 TOPS &21 TOPS &20W\\ 
Jetson Orin Nano &7.1GB &67 TOPS &67 TOPS &15W\\
Jetson Orin NX &14.2GB &82 TOPS &82 TOPs &25W\\
\bottomrule
 \end{tabular}
\end{table}

\begin{figure*}[t]
    \centering
    \begin{minipage}[t]{\linewidth}
        \centering
        \begin{tabular}{@{\hskip 0pt}c@{\hskip 8pt}c@{\hskip 8pt}c@{\hskip 0pt}}
            \includegraphics[width=\dimexpr(\linewidth-16pt)/3\relax]{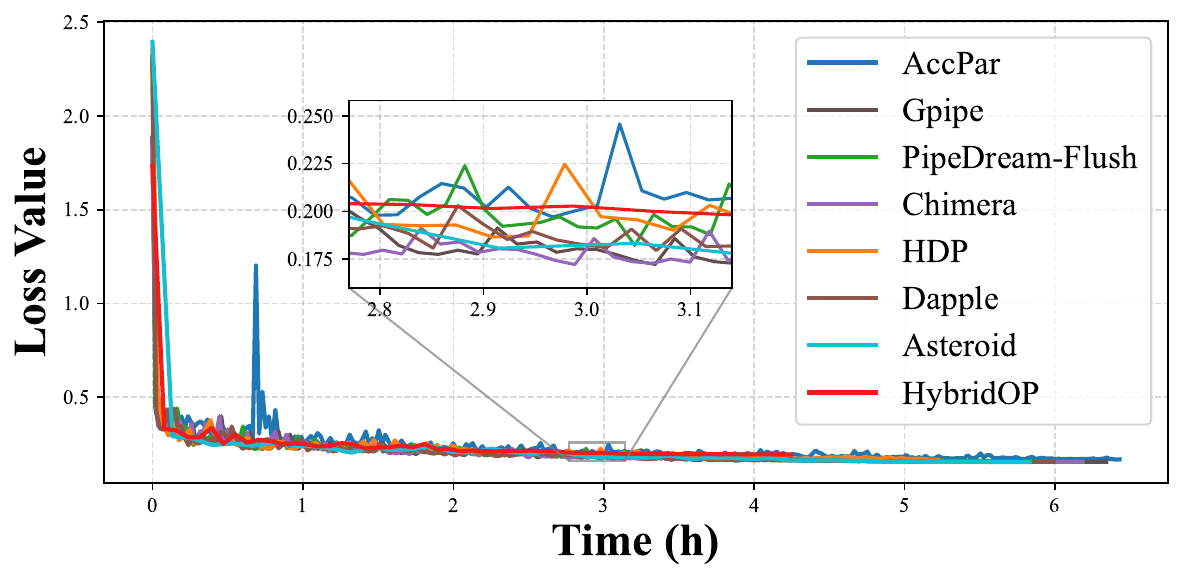} &
            \includegraphics[width=\dimexpr(\linewidth-16pt)/3\relax]{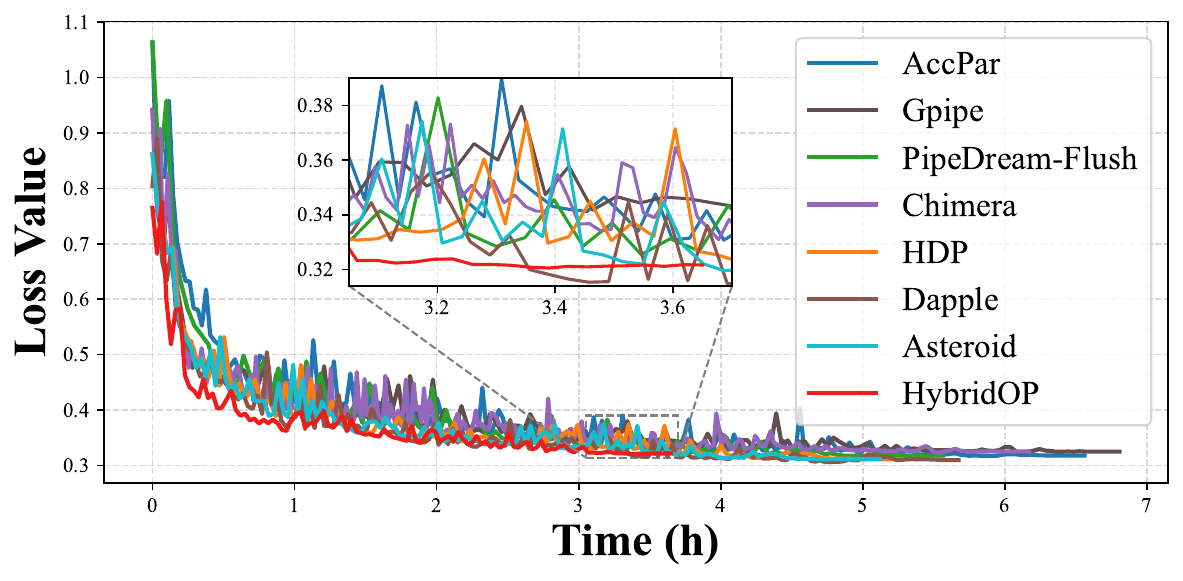} &
            \includegraphics[width=\dimexpr(\linewidth-16pt)/3\relax]{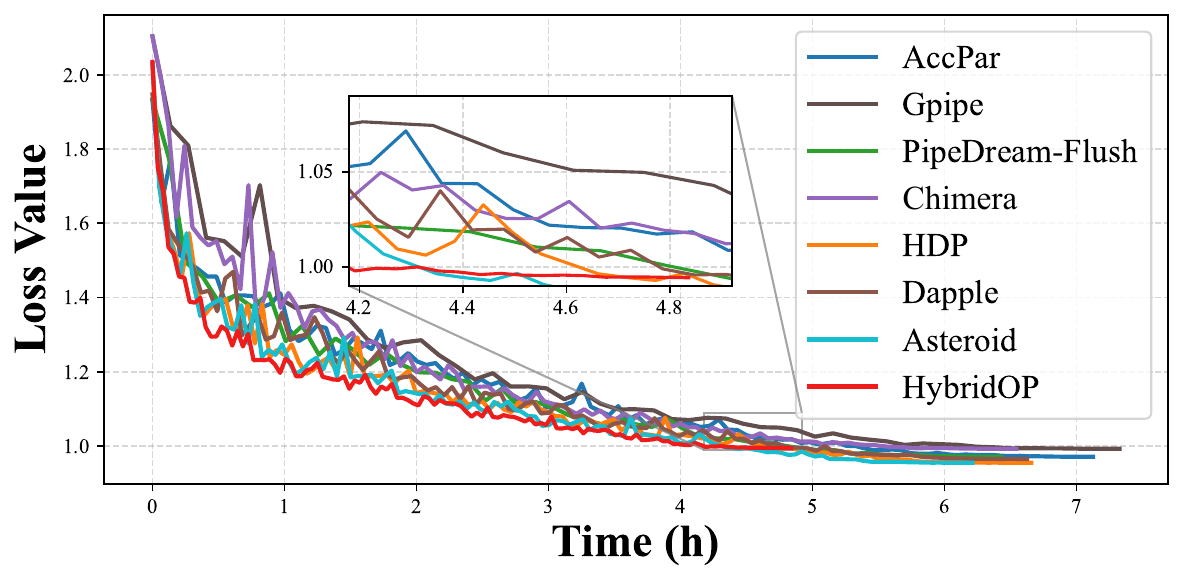} \\
            (a) LLaMA-3.2-3B@AGNEWS & (b) LLaMA-3.2-3B@Multi-RC & (c) LLaMA-3.2-3B@SQuAD \\
            \includegraphics[width=\dimexpr(\linewidth-16pt)/3\relax]{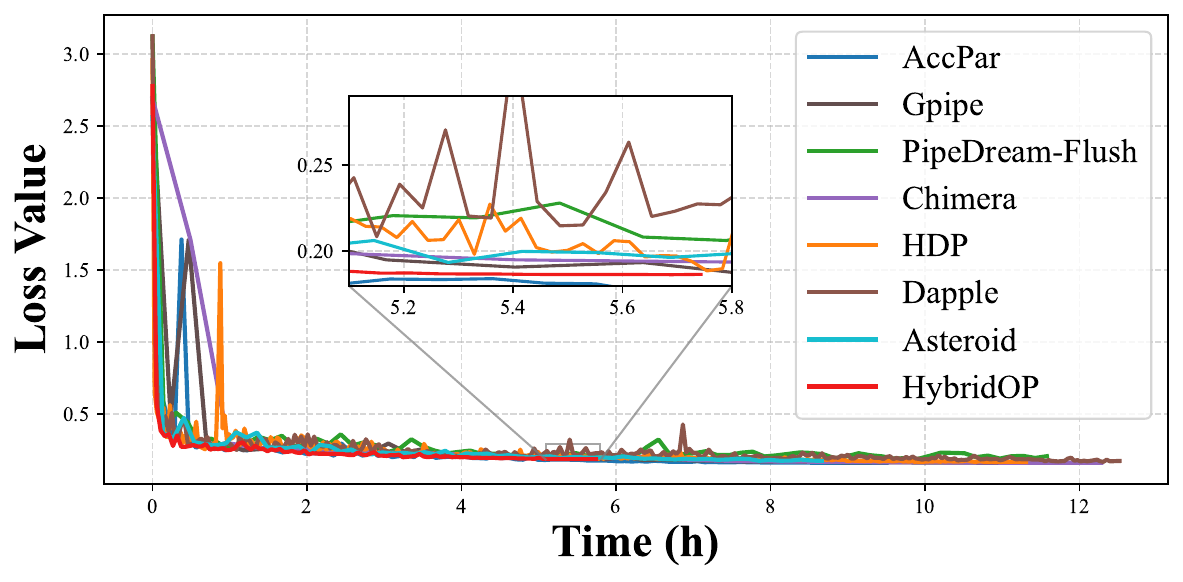} &
            \includegraphics[width=\dimexpr(\linewidth-16pt)/3\relax]{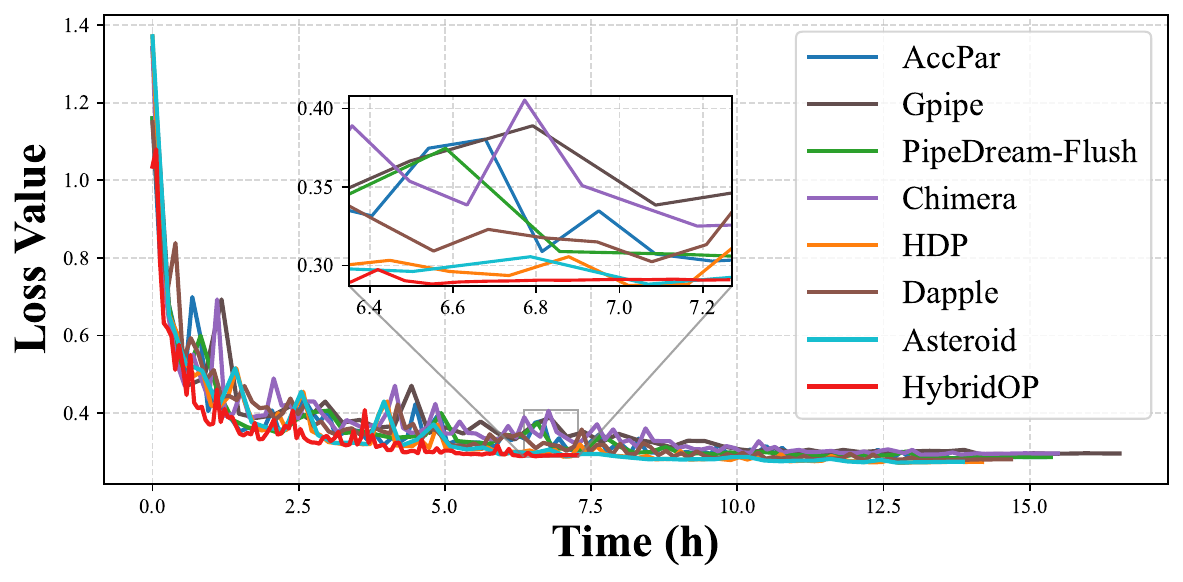} &
            \includegraphics[width=\dimexpr(\linewidth-16pt)/3\relax]{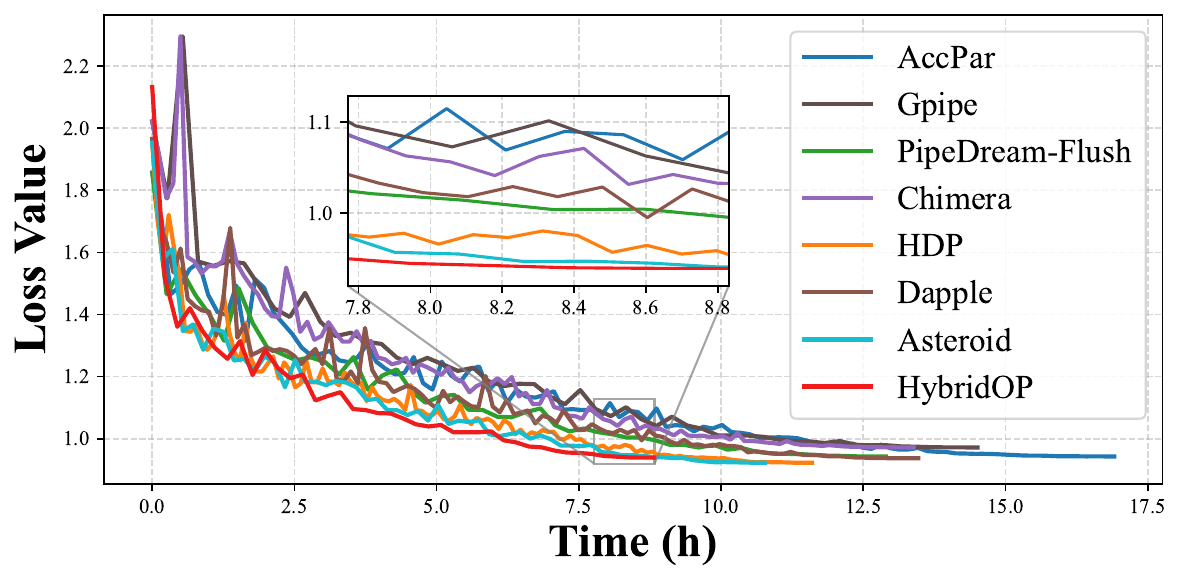} \\
            (d) LLaMA-3.1-8B@AGNEWS & (e) LLaMA-3.1-8B@Multi-RC & (f) LLaMA-3.1-8B@SQuAD \\
        \end{tabular}
    \end{minipage}
    \caption{Loss curves across different models and different datasets.}
    \label{fig:loss_curve}
\end{figure*}

\section{Evaluation}
\label{sec:eval}

\subsection{Experimental Setup}
\noindent\textbf{Hardware Testbed.}
We build the real-world hardware testbed, including the e-NPUs: \emph{Huawei Atlas 200I DK A2}, and e-GPUs: \emph{NVIDIA Jetson Orin, Xavier}. The detailed memory capacity, computing capability, and power mode are shown in Tab.\ref{tab:clients-variants}.

\noindent\textbf{Implementation.}
We configure \emph{CANN version 8.0}~\cite{cann} for \emph{Atlas 200I DK A2} devices, and \emph{Jetpack version 5.2}~\cite{jetpack} for all the Jetson devices, respectively. 
The \attname system is implemented using the PyTorch~\cite{pytorch} along with the \emph{torch\_npu} libraries. 
The communication among the heterogeneous devices in \attname and all baseline models is implemented using \textsc{torch.distributed} with the \textsc{GLOO} backend.
\rev{Each device connects to an Ethernet switch through one 1\,Gb/s NIC.
Sends and receives overlap computation on subsequent micro-batches.}
The core of \attname is implemented using \textbf{1300+ lines} of Python.

\noindent\textbf{Baselines.} 
We compare \attname with a total of 7 widely used baselines.  
\begin{itemize}[nolistsep]
    \setlength{\leftmargin}{0pt}
    \item Tensor Parallelism (TP): \emph{Accpar}~\cite{song2020accpar} divides layers into heterogeneous devices with different tensor sizes.
    \item Pipeline Parallelism (PP): \emph{GPipe}~\cite{huang2019gpipe} divides the model into sequential stages in the pipeline. 
    \rev{\emph{PipeDream-Flush}~\cite{narayanan2021memory} interleaves
forward and backward micro-batches to reduce retained activation memory.} 
    \emph{Chimera}~\cite{li2021chimera} is a bi-directional pipeline scheme to place two pipeline stages on each device to reduce the bubble rate. 
    \item Hybrid Parallelism (HP): 
    \emph{Hybrid Data Parallelism (HDP)}~\cite{park2020hetpipe} facilitates parallel training across heterogeneous device groups by employing intra-group PP and inter-group DP. 
    \emph{Dapple}~\cite{fan2021dapple} proposes a hybrid pipeline parallelism (HPP) by employing intra-group DP and inter-group PP. 
    \emph{Asteroid}~\cite{ye2024asteroid} adopts a HPP and partitions the layers for maximizing throughput in the resource-limited scenarios.
\end{itemize}



\noindent\textbf{Fine-tuning and Evaluation.} 
We conducted the parameter-efficient fine-tuning LoRA~\cite{hu2022lora} 
experiments for LLaMA-3.2-3B and LLaMA-3.1-8B~\cite{dubey2024llama} with three different NLP datasets:
(1) \emph{AGNEWS} dataset~\cite{zhang2015character} is a sequence classification dataset with 4 classes, including 120k training samples and 7.6k testing samples. 
The max length of sequence is set to 384. 
(2) \emph{Multi-RC} dataset~\cite{khashabi2018looking} is a question answering dataset, including $>27k$ training samples and $>4.8k$ testing samples. 
The max length of sequence is set to 1024. 
(3) \emph{SQuAD} dataset~\cite{rajpurkar2016squad} is a reading comprehension dataset, where the answer to each question is a section of text or span of the reading passage. The number of training and testing samples is $>87k$ and $>10k$, respectively. 
The max length of sequence is set to 1024. 

For all experiments, we report \textbf{throughput}, \textbf{time to target task performance (T.T.)}, and \textbf{final full-model task scores} (accuracy and F1, as applicable). Convergence time in the experiments denotes elapsed training time to the reported task target.
We report computation utilization $Com_{uti}$ as the fraction of device time spent computing. 
This metric captures the effect of pipeline stalls and the use of available e-NPU time for early-exit forward passes.

\begin{figure*}[t]
    \centering
    \begin{minipage}[t]{\linewidth}
        \centering
        \begin{tabular}{@{\hskip 0pt}c@{\hskip 1pt}c@{\hskip 1pt}c@{\hskip 1pt}c@{\hskip 0pt}}
            \includegraphics[width=0.23\linewidth]{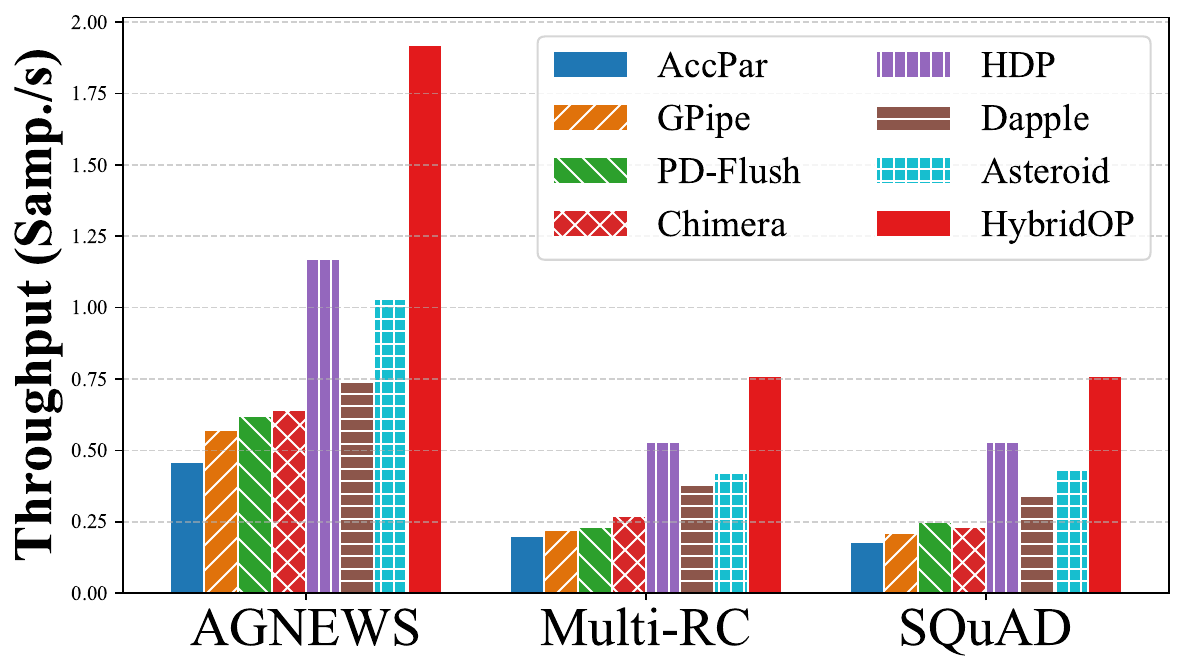} &
            \includegraphics[width=0.23\linewidth]{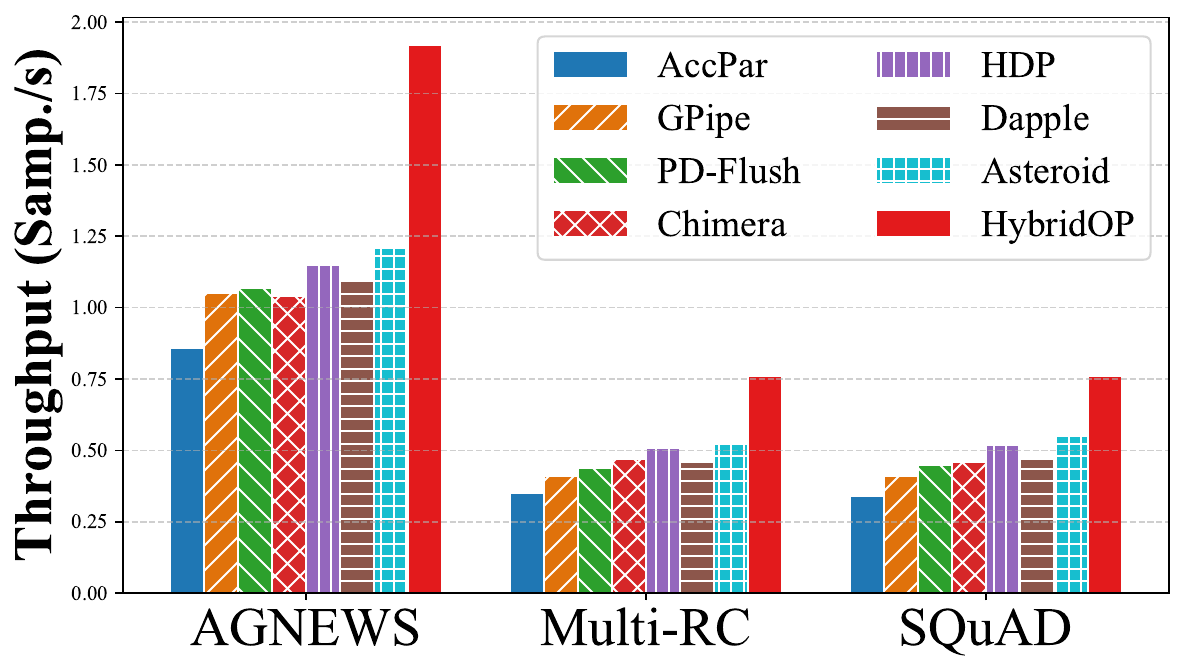} &
            \includegraphics[width=0.23\linewidth]{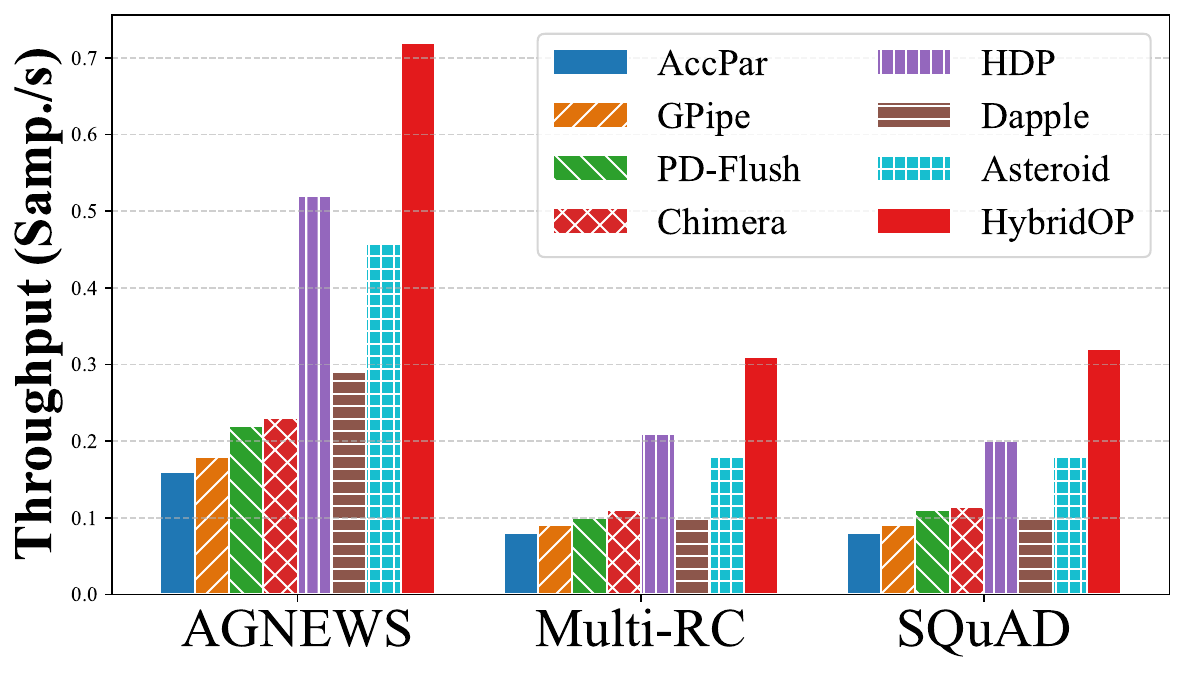} &
            \includegraphics[width=0.23\linewidth]{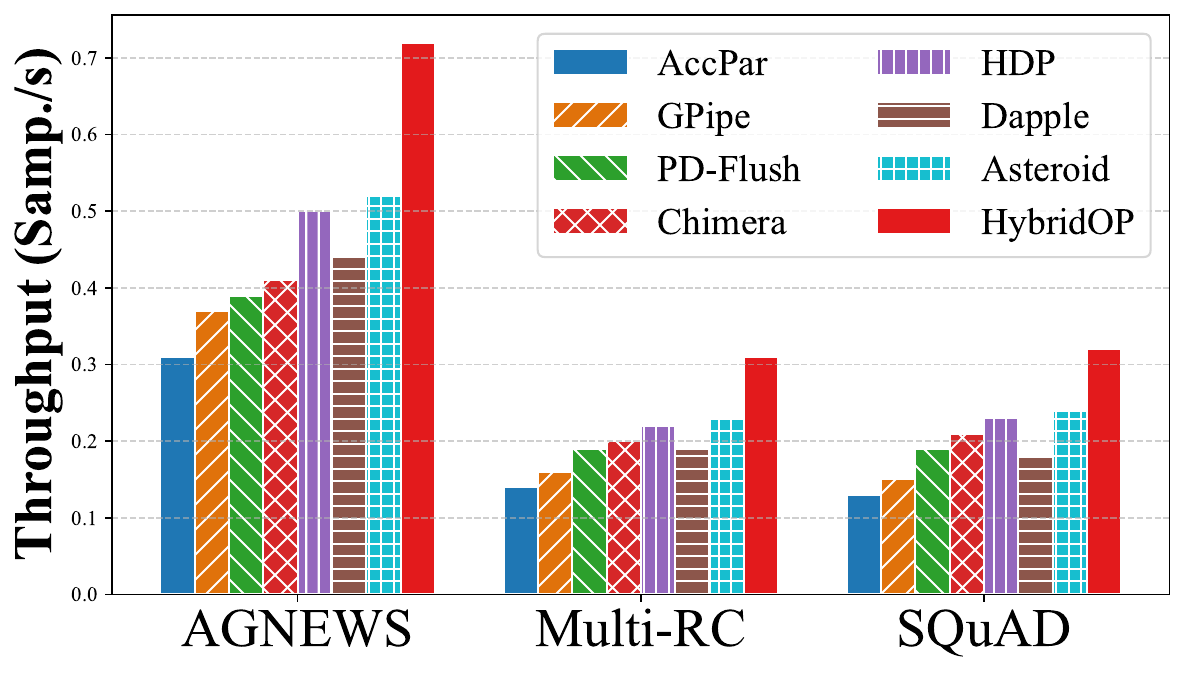}\\
            \makecell{\footnotesize (a) LLaMA-3.2-3B\\\footnotesize (2*e-NPUs+4*e-GPUs)} & \makecell{\footnotesize (b) LLaMA-3.2-3B\\\footnotesize (4*e-GPUs)} & \makecell{\footnotesize (c) LLaMA-3.1-8B\\\footnotesize (4*e-NPUs+6*e-GPUs)} & \makecell{\footnotesize (d) LLaMA-3.1-8B\\\footnotesize (6*e-GPUs)}\\
        \end{tabular}
    \end{minipage}
    \vspace{-0.4em}
    \caption{Throughput across different experimental settings.}
    \vspace{-0.4em}
    \label{fig:throughput}
\end{figure*}

\noindent\textbf{Experimental Details.}
For fine-tuning the LLaMA-3.2-3B, we use \emph{2 Atlas 200I DK A2 + 2 Jetson Orin Nano  + 2 Jetson Orin NX}. 
For the LLaMA-3.1-8B, \emph{4 Atlas 200I DK A2 + 2 Jetson Orin Nano devices + 2 Jetson Xavier NX +  2 Jetson Orin NX} are chosen. 
\attname uses the mixed-device configurations in Figs.~\ref{fig:throughput}(a) and~\ref{fig:throughput}(c).
The baselines are evaluated in both these configurations and the corresponding e-GPU-only configurations in Figs.~\ref{fig:throughput}(b) and~\ref{fig:throughput}(d), allowing comparison with and without the additional e-NPUs.

We fine-tune the LLMs with  
early stopping strategy and the Adam optimizer~\cite{kingma2014adam}, the LoRA rank is set as 8 and LoRA alpha is 16.  
\rev{The number of full-model perturbation directions per micro-batch is $Q=12$ for LLaMA-3.2-3B and
$Q=20$ for LLaMA-3.1-8B. These counts exclude the additional early-exit
perturbation directions. 
The number of early-exit perturbation directions $Q'_t$ adapts to available e-NPU time using the stop-injection rule in Sec.~\ref{sec:early_feature}, and partially completed directions use only their completed micro-batches.}  
We set the initial learning rate as 5e-5 for \emph{AGNEWS} and \emph{Multi-RC} datasets, and as 2e-5 for \emph{SQuAD} dataset. 


\subsection{Efficiency of \attname}
\label{exp:pipeline_efficiency}
\begin{figure*}[t]
    \centering
    \begin{minipage}[t]{\linewidth}
        \centering
        \begin{tabular}{@{\hskip 0pt}c@{\hskip 1pt}c@{\hskip 1pt}c@{\hskip 1pt}c@{\hskip 0pt}}
            \includegraphics[width=0.23\linewidth]{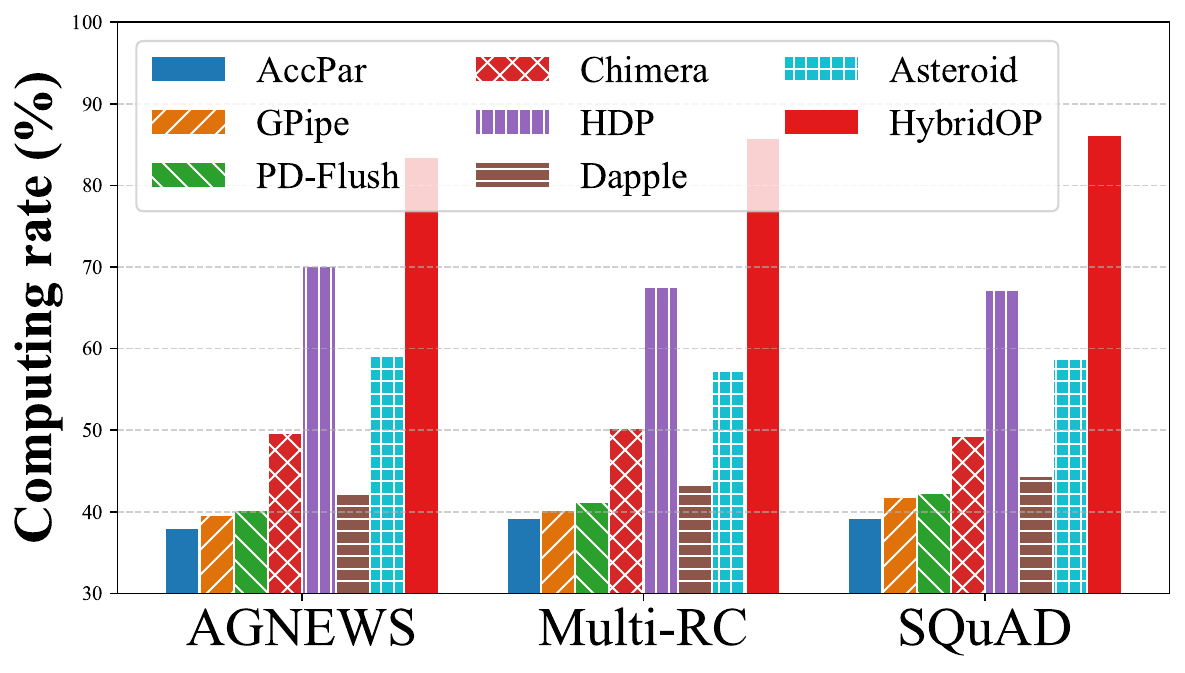} &
            \includegraphics[width=0.23\linewidth]{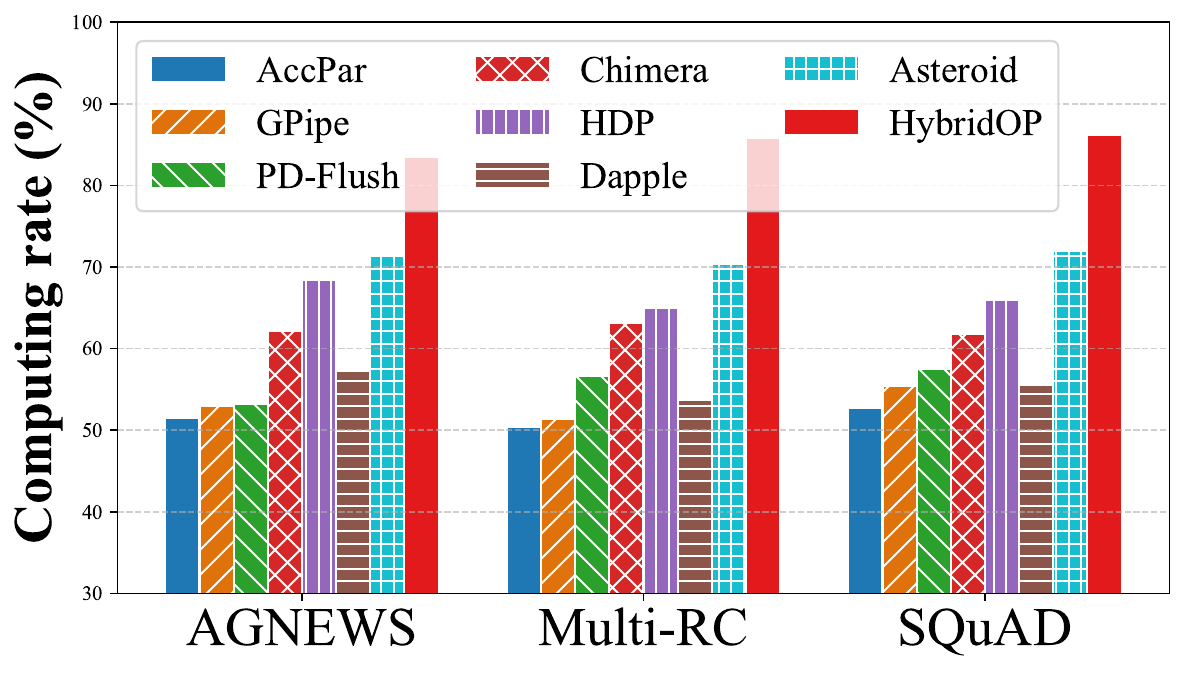} &
            \includegraphics[width=0.23\linewidth]{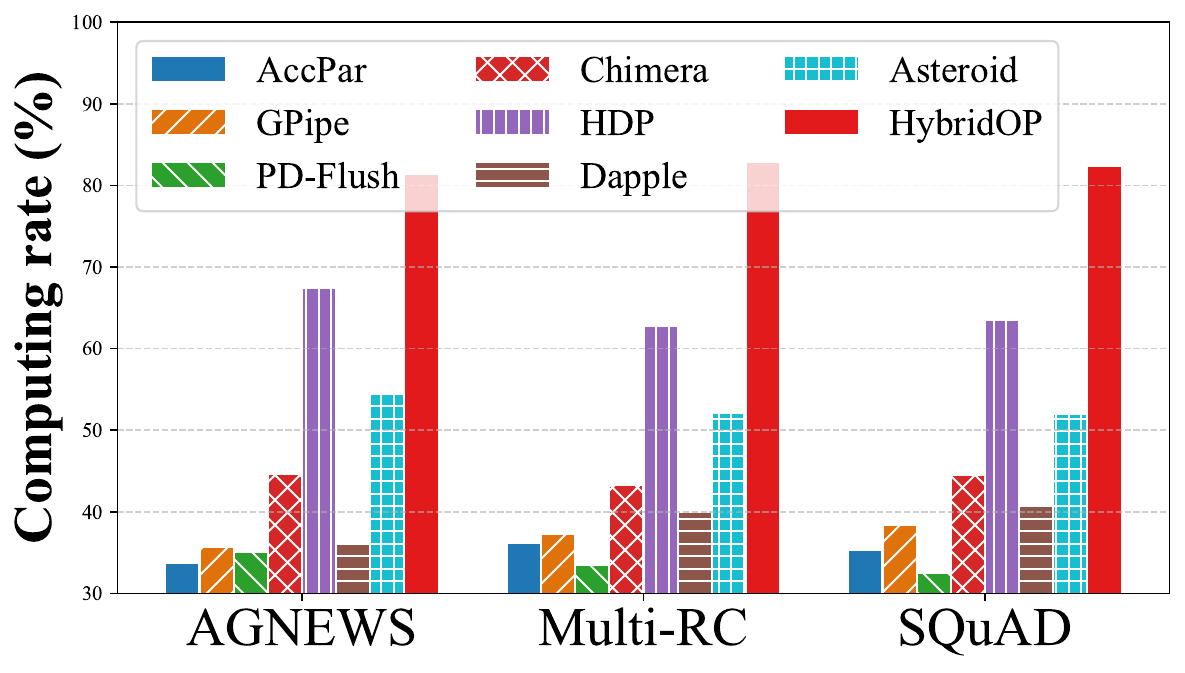} &
            \includegraphics[width=0.23\linewidth]{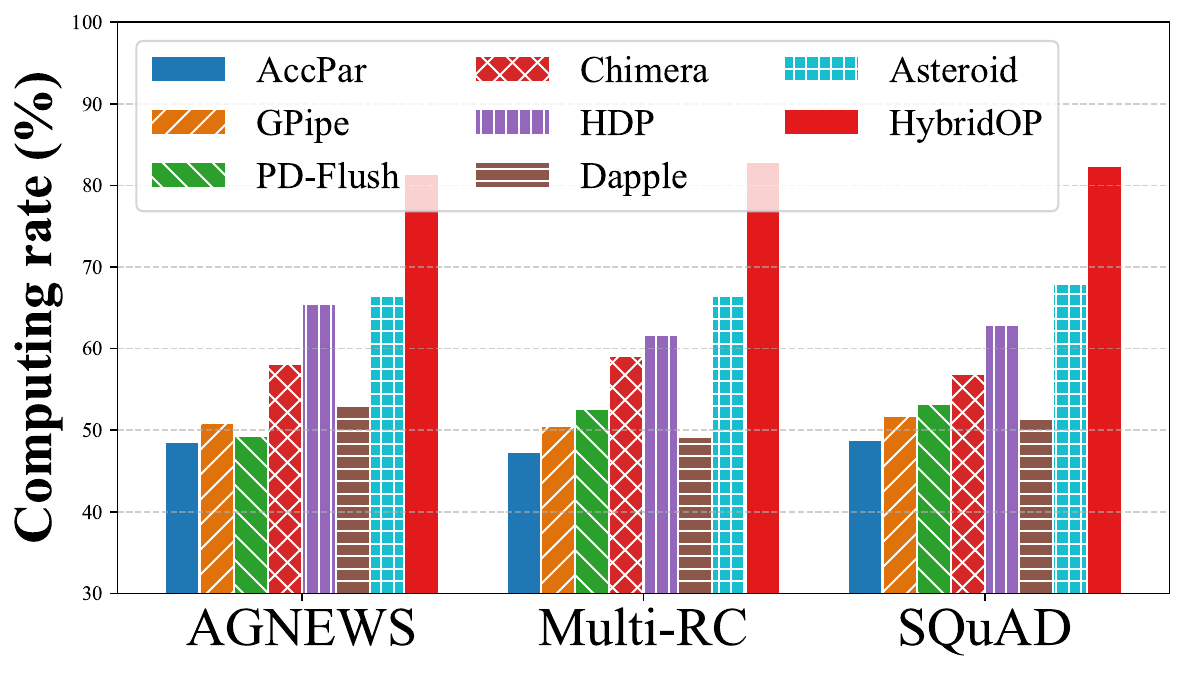}\\
             \makecell{\footnotesize (a) LLaMA-3.2-3B\\\footnotesize (2*e-NPUs+4*e-GPUs)} & \makecell{\footnotesize (b) LLaMA-3.2-3B\\\footnotesize (4*e-GPUs)} & \makecell{\footnotesize (c) LLaMA-3.1-8B\\\footnotesize (4*e-NPUs+6*e-GPUs)} & \makecell{\footnotesize (d) LLaMA-3.1-8B\\\footnotesize (6*e-GPUs)}\\
        \end{tabular}
    \end{minipage}
    \vspace{-0.4em}
    \caption{Computation utilization rate across different experimental settings.}
    \label{fig:curate}
\end{figure*}

\begin{revisionblock}
Figures~\ref{fig:throughput} and~\ref{fig:curate} compare throughput
and computation utilization for the two models on all three tasks.
\attname uses the mixed e-NPU/e-GPU pools, while the baselines also run
on the corresponding e-GPU-only pools. This comparison tests whether
the additional e-NPUs contribute useful training capacity.

In the mixed configurations, \attname achieves $3.8$--$4.5\times$ the
throughput of \emph{AccPar}. For example, on LLaMA-3.2-3B with AGNEWS,
throughput is 1.92 versus 0.46 samples/s, and computation utilization is
83.53\% versus 37.97\%. AccPar performs frequent all-gather operations
across devices, adding communication on the 1\,Gb/s links. Pipeline
partitioning exchanges tensors at stage boundaries, reducing this
communication burden.
\end{revisionblock}

\begin{figure*}[t]
  \centering
  \includegraphics[width=\linewidth]{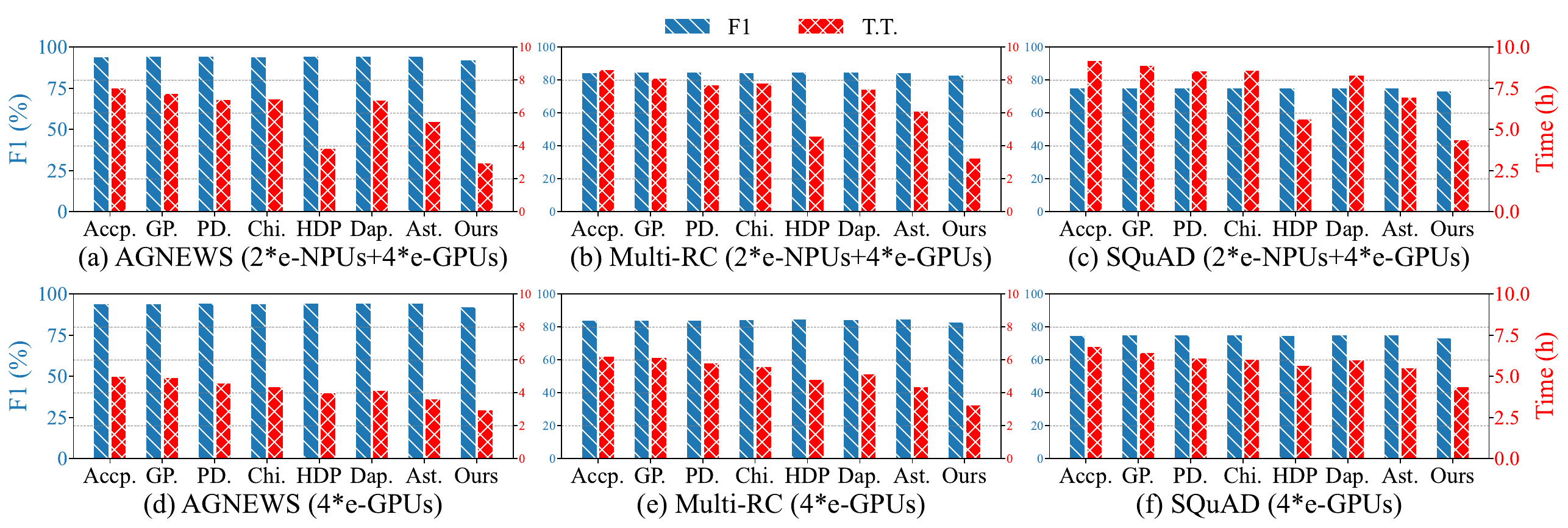}
  \caption{
  \rev{Final full-model F1 scores and convergence time (T.T.) for LLaMA-3.2-3B.}
  }
  \label{fig:accuracy_and_time_llama3b}
\end{figure*}

\begin{revisionblock}
Compared with \emph{GPipe}, \emph{PipeDream-Flush}, and \emph{Chimera} in the mixed configurations, \attname delivers $3.37$--$4.00\times$, $2.91$--$3.30\times$, and $2.81$--$3.30\times$ throughput, respectively. The e-GPU-only results help explain this gap: on 3B AGNEWS, GPipe reaches 1.05 samples/s without e-NPUs but only 0.57 samples/s when they participate; utilization also falls from 52.92\% to 39.62\%. More devices therefore do not necessarily make training faster. PipeDream-Flush and Chimera improve activation storage or pipeline scheduling, but their e-NPU stages still perform backward computation. \attname confines backpropagation to e-GPUs and assigns forward-only work to e-NPUs, then balances both the unperturbed computation and the repeated perturbed forwards.

\emph{HDP} mitigates the e-NPU slowdown by placing e-NPUs in a separate data-parallel group with a micro-batch size of one. Its 3B AGNEWS throughput changes only from 1.15 to 1.17 samples/s when e-NPUs are added, but remains below \attname's 1.92 samples/s. Across the mixed tests, \attname achieves $2.00$--$3.20\times$ the throughput of \emph{Dapple} and $1.57$--$1.86\times$ that of \emph{Asteroid}.
The advantage over Asteroid remains $1.33$--$1.59\times$ when that baseline uses only e-GPUs. \attname's utilization stays above 81\% across the tested workloads, compared with approximately 52\%--59\% for mixed-device Asteroid. Thus the benefit persists relative to a planner designed for heterogeneous edge devices: avoiding e-NPU backpropagation changes the computation and activation-memory costs that the layer allocation must balance.
\end{revisionblock}

\subsection{\rev{Convergence Performance}}
\begin{figure*}[t]
  \centering
  \includegraphics[width=\linewidth]{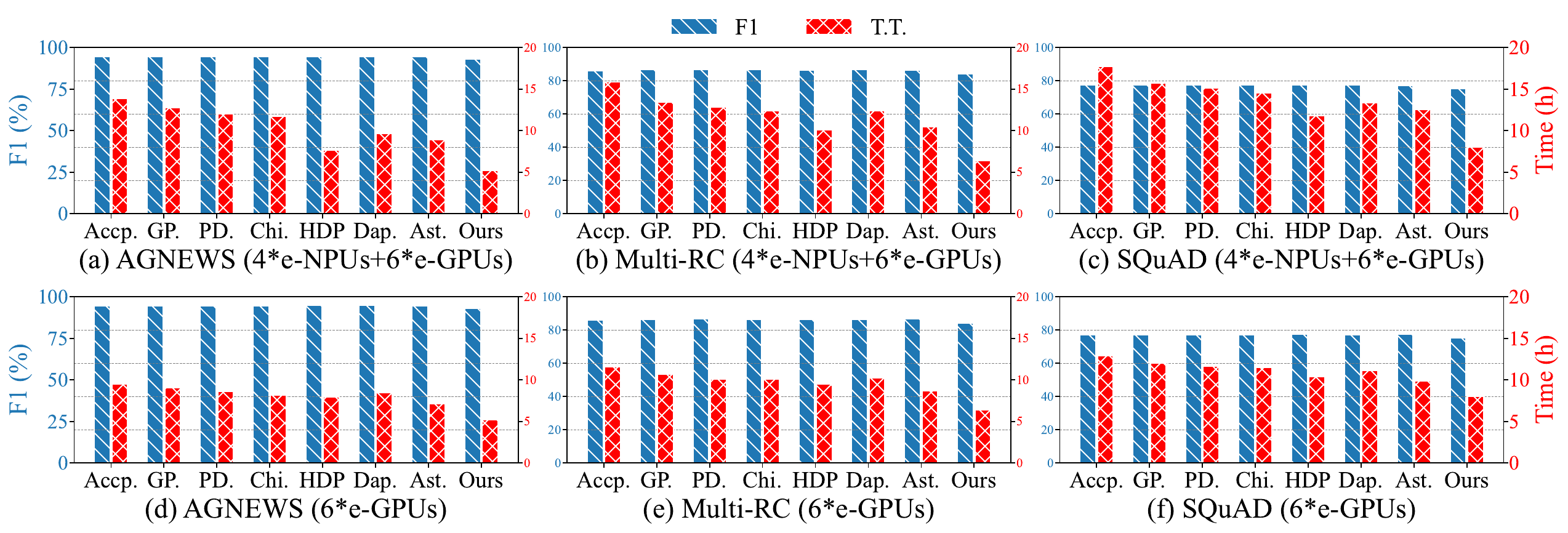}
  \caption{
  \rev{Final full-model F1 scores and convergence time (T.T.) for LLaMA-3.1-8B.}
  }
  \label{fig:accuracy_and_time_llama8b}
\end{figure*}

\begin{revisionblock}
We evaluate convergence through the loss curves, final F1 scores, and elapsed training time. Figure~\ref{fig:loss_curve} plots loss against wall-clock time for the six model--task combinations. The HybridOP curves decrease and eventually stabilize, as do those of the baselines. 
Figures~\ref{fig:accuracy_and_time_llama3b} and~\ref{fig:accuracy_and_time_llama8b} report the quality reached and the corresponding convergence time.

On 3B Multi-RC, \attname reaches 82.96\% F1 in 3.26 hours, compared with 84.66\% in 6.12 hours for mixed-device Asteroid. The reported training time is 46.7\% shorter, with a 1.70 percentage-point F1 difference. On 8B AGNEWS, the corresponding results are 92.89\% F1 in 5.24 hours for \attname and 94.58\% in 8.91 hours for Asteroid, giving a 41.2\% time reduction and a 1.69 percentage-point F1 difference. Across the three tasks, the time reductions relative to mixed-device Asteroid range from 37.5\% to 46.7\% for 3B and from 36.1\% to 41.2\% for 8B; the F1 gaps are approximately 1.7--2.3 percentage points.

The time advantage also remains when Asteroid avoids e-NPU backward computation by using only e-GPUs: \attname reduces the reported time by 17.9\%--26.5\% across the six model--task combinations. The comparison therefore shows faster training in elapsed time together with a modest, measured difference in final quality. Finite-direction ZO updates need not follow the same optimization trajectory as backpropagation, which is why both loss behavior and final scores are reported.

\end{revisionblock}

\subsection{Impact of Model Scale}
\label{exp:different_scales}
\begin{revisionblock}
We compare the 3B and 8B deployments to examine whether the advantage
persists for the larger model. Averaging the reported times over the
three tasks, \attname requires 3.54 hours for 3B and 6.56 hours for
8B, while mixed-device Asteroid requires 6.21 and 10.64 hours,
respectively. The larger model increases the training cost, but
\attname still completes the 8B tasks sooner and maintains
$1.57$--$1.78\times$ Asteroid's throughput in that configuration.

The 8B experiments use four e-NPUs and six e-GPUs with $Q=20$, compared
with two e-NPUs and four e-GPUs with $Q=12$ for 3B. These results therefore
describe the model-specific deployments, including the larger device
pool and additional perturbed forwards. The planner uses the costs and
memory limits of each configuration to select its layer allocation.
Keeping the e-NPU stages forward-only remains useful at 8B, where
model storage and the activations required for e-GPU backpropagation
place greater demands on the available memory.
\end{revisionblock}

\begin{figure}[t]
	\centering
	\begin{subfigure}{0.49\linewidth}
		\centering
		\includegraphics[width=0.99\linewidth]{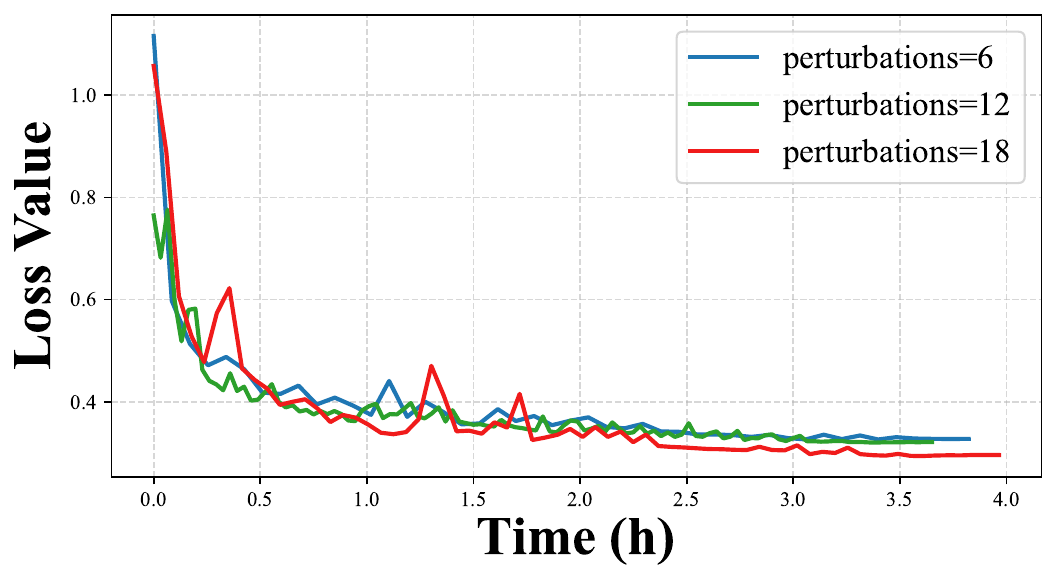}
		\caption{Loss curve with different numbers of perturbations.}
		\label{fig:pertubation_efficiency}
	\end{subfigure}
    \centering
	\begin{subfigure}{0.49\linewidth}
		\centering
		\includegraphics[width=0.99\linewidth]{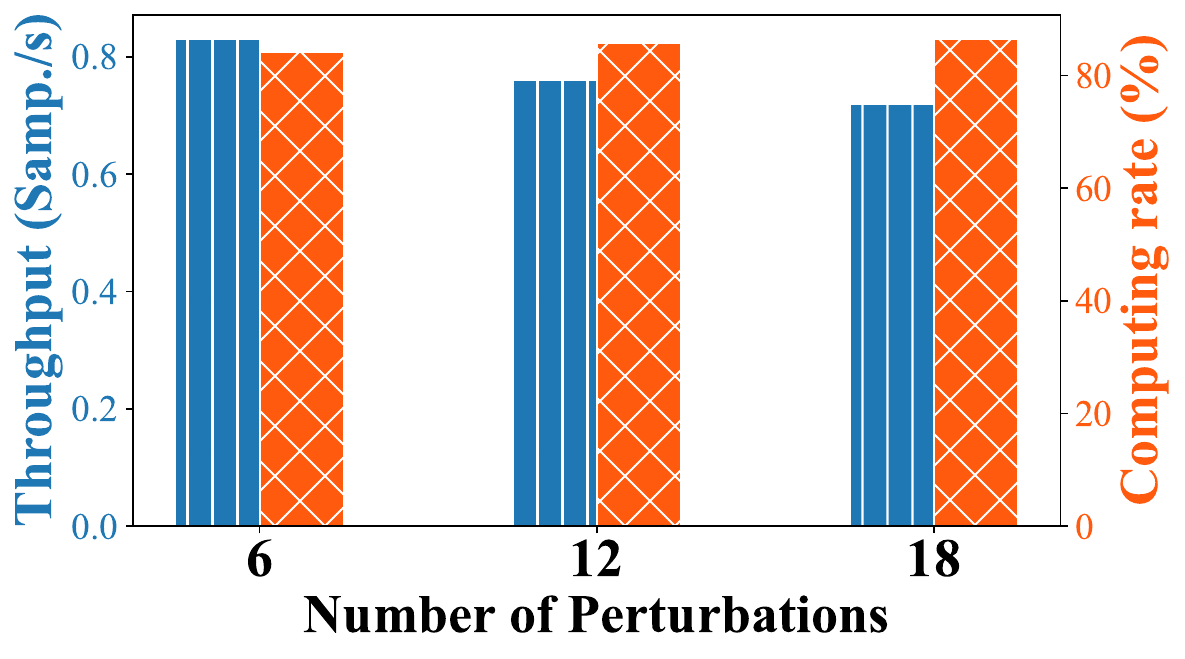}
		\caption{Comparison on throughput and computation utilization.}
		\label{fig:exppertubation_number}
	\end{subfigure}
	\caption{Comparison of different numbers of perturbations.}
	\label{fig:exppertubations}
\end{figure}

\subsection{Perturbations Analysis}
\begin{revisionblock}
We vary the number of full-model perturbation directions
$Q\in\{6,12,18\}$ when fine-tuning LLaMA-3.2-3B on Multi-RC,
retaining the early-exit mechanism. Figure~\ref{fig:pertubation_efficiency}
shows final losses of approximately 0.33, 0.32, and 0.30 for the three
settings. The plotted runs finish at about 3.82, 3.65, and 3.97 hours,
respectively. Thus $Q=18$ reaches a lower loss, whereas $Q=12$ has
the shortest run among the tested settings.

Figure~\ref{fig:exppertubation_number} shows the execution cost of this
additional sampling. Throughput decreases from 0.83 to 0.76 and
0.72 samples/s as $Q$ increases, a 13.3\% reduction from 6 to 18
directions. Computation utilization changes much less, from 84.25\%
to 85.77\% and 86.43\%. The devices remain busy, but process fewer
training samples per second because each sample requires more forward
evaluations. Averaging more directions reduces direction-sampling
variance, while each additional full-model direction also requires
another forward pass through the e-GPU stages. The lower final loss at
$Q=18$ therefore comes with a higher computation cost.

The $Q=12$ setting offers a useful balance between loss, elapsed
time, and throughput in this sweep, supporting the 3B default used in
the other experiments. The following ablation isolates how much the
early-exit mechanism contributes to using the available e-NPU time.
\end{revisionblock}

\subsection{Ablation Study}
\label{subsec:ablation_study}
\begin{revisionblock}
We enable and disable early-exit fine-tuning for LLaMA-3.2-3B on
AGNEWS, using the same device configuration and full-model
perturbation count. This comparison isolates the additional local
forward evaluations. In Table~\ref{tab:exp_early_exit}, utilization
increases from 77.59\% to 83.53\%, a gain of 5.94 percentage points,
and convergence time falls from 3.21 to 2.98 hours (7.2\%). Accuracy
increases from 91.96\% to 92.16\%, and F1 from 92.04\% to 92.33\%.

Throughput changes from 1.95 to 1.92 samples/s, a small 1.5\%
decrease. The shorter training time therefore accompanies additional
task supervision and higher utilization, rather than a higher rate of
processing full-model training samples. The extra evaluations stop at
the e-NPU head and supply more information for its gradient estimate.
In this experiment, that benefit outweighs the small throughput cost,
supporting the use of otherwise idle e-NPU time for local training.
\end{revisionblock}

\begin{table}[t]
\caption{Effectiveness of the newly designed early-exit fine-tuning strategy.}
\label{tab:exp_early_exit}
\centering
\renewcommand{\arraystretch}{1.1}
\setlength{\tabcolsep}{4pt}
\begin{tabular}{cccccc}
\toprule
{Methods}&{Acc(\%)}&{F1(\%)}&{T.T.(h)}&{Throughput}&{$Com_{uti}$(\%)} \\
\midrule
w/o &91.96  &92.04  &3.21 &1.95 &77.59\\ 
with &92.16 &92.33 &2.98 &1.92 &83.53\\ 
\bottomrule
 \end{tabular}
\end{table}

\subsection{System Overhead}
\label{exp:system_overhead}
\begin{figure}[t]
	\centering
	\begin{subfigure}{0.49\linewidth}
		\centering
		\includegraphics[width=0.99\linewidth]{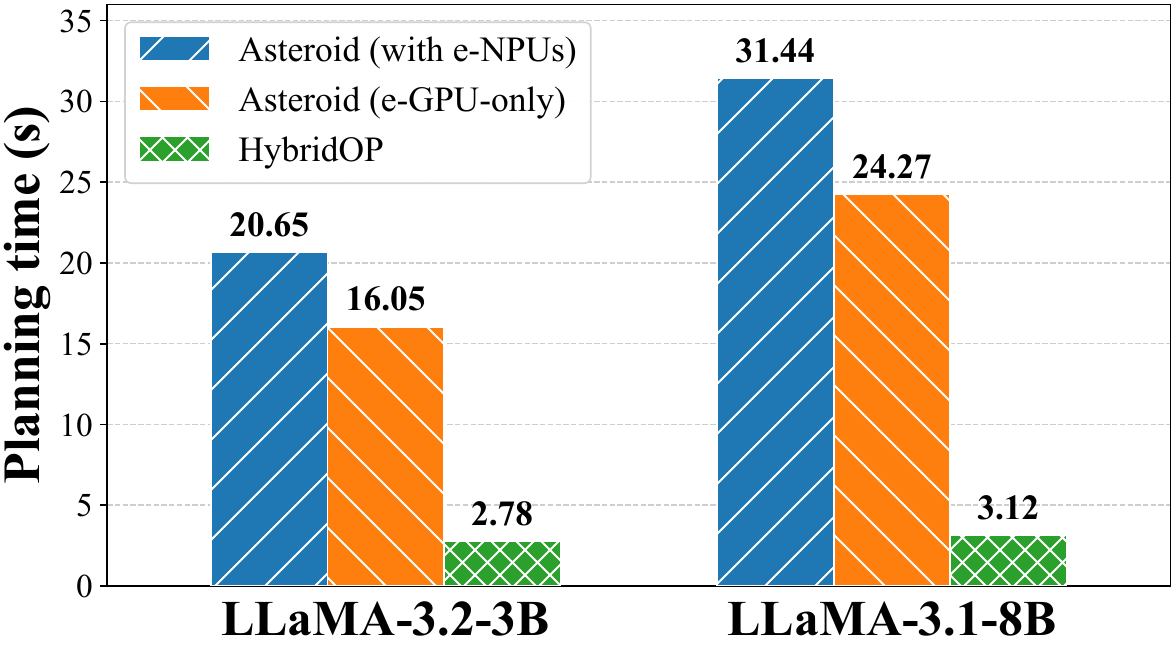}
		\caption{Planning time.}
		\label{fig:planer_time}
	\end{subfigure}
	\centering
	\begin{subfigure}{0.49\linewidth}
		\centering
		\includegraphics[width=0.99\linewidth]{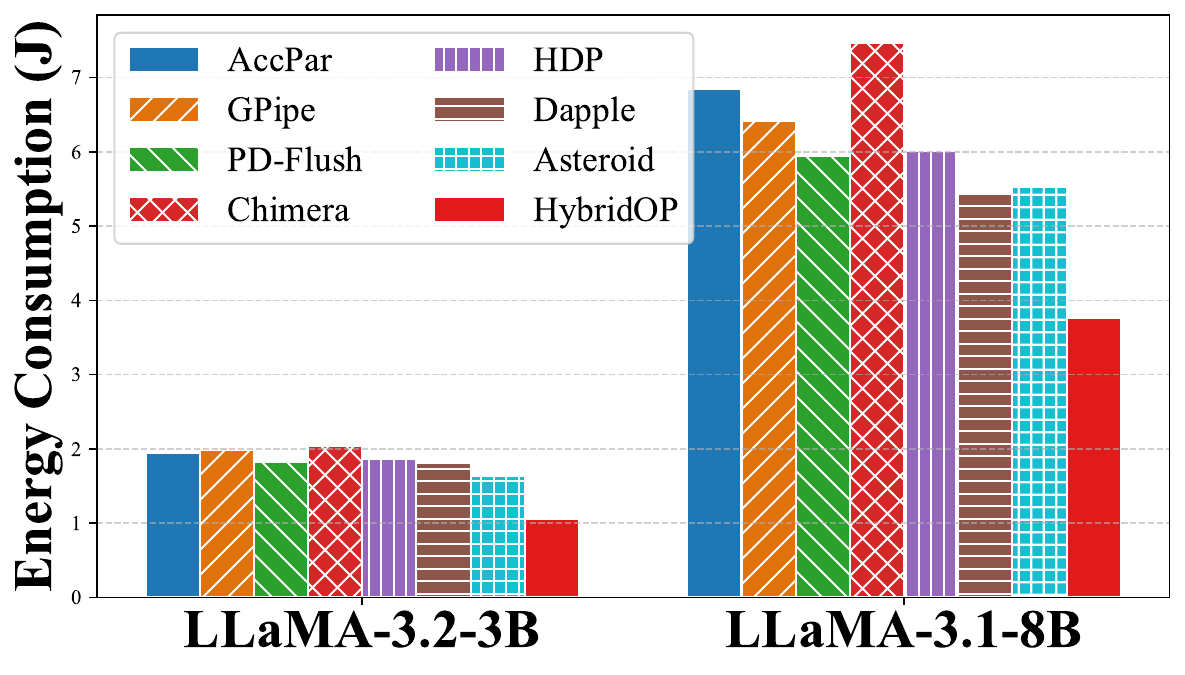}
		\caption{Energy per training sample.}
		\label{fig:energy_consumption}
	\end{subfigure}
	\caption{Comparison of system overhead.}
	\label{fig:system_overhead}
\end{figure}

\begin{revisionblock}
We measure the cost of computing a layer partition on a Jetson Orin
NX. In Fig.~\ref{fig:planer_time}, the \attname planner takes
2.78 seconds for LLaMA-3.2-3B with 28 transformer blocks and 3.12
seconds for LLaMA-3.1-8B with 32 blocks. Asteroid takes 20.65 and
31.44 seconds with e-NPUs, and 16.05 and 24.27 seconds in the
corresponding e-GPU-only configurations. The measured planning speedups
are therefore $5.8$--$10.1\times$ across these comparisons.

The search reuses interval estimates and evaluates candidates through
the e-NPU and e-GPU dynamic programs, avoiding enumeration of complete layer partitions.
Despite the larger model and device pool in the 8B setting, planning
still takes only a few seconds. Under the fixed experimental
configurations, the resulting partition is used throughout fine-tuning,
so this search cost is small relative to the multi-hour training runs
in Figs.~\ref{fig:accuracy_and_time_llama3b}
and~\ref{fig:accuracy_and_time_llama8b}.
\end{revisionblock}

\begin{revisionblock}
We also measure energy per training sample on AGNEWS for both
models. Figure~\ref{fig:energy_consumption} reports 1.06 J for 3B and
3.76 J for 8B, compared with 1.64 J and 5.53 J for Asteroid, giving
reductions of 35.4\% and 32.0\%. The largest reduction is 49.7\%
relative to Chimera's 7.47 J in the 8B experiment. The lower
per-sample energy values are consistent with
avoiding inefficient e-NPU backward execution and processing samples with
less time lost to pipeline stalls.
\end{revisionblock}

\section{Related Work}
\label{sec:related_work}
\subsection{On-device LLMs fine-tuning}
On-device LLM fine-tuning~\cite{qin2024enabling, shen2025will} leverages locally collected data to specialize LLMs while preserving data privacy, making it a promising approach for privacy-sensitive edge applications. 
However, the huge memory overhead and computational demands of LLMs pose significant challenges for deployment on resource-constrained edge accelerators. 

\noindent{\textbf{On-device LLMs standalone fine-tuning.}} Existing approaches have attempted to alleviate these challenges through model compression techniques, including pruning~\cite{jiang2022model, frantar2023sparsegpt, xu2025lightweight}, quantization~\cite{zhou2025gsq, gao2025federated}, and distillation~\cite{chen2025c2kd} to construct lightweight models suitable for edge deployment. 
Other works focus on maximizing the utilization of edge resources through attention optimization~\cite{liu2024mobilellm} and memory management~\cite{liaw2025memascend, wang2022melon, rajbhandari2020zero}. \rev{These techniques reduce per-device resource requirements and can
complement collaborative fine-tuning.}

\noindent{\textbf{On-device LLMs collaborative fine-tuning.}} 
An alternative and complementary approach is to unify heterogeneous edge accelerators to perform distributed fine-tuning of LLMs, thereby achieving more efficient on-device model specialization. 
Several recent works have explored this direction~\cite{ma2025splitfrozen, ye2024asteroid, ouyang2024pluto, chen2025confidant, hao2021eddl, li2025ringada} by collaboratively scheduling multiple accelerators to accelerate model fine-tuning. 
For instance, Asteroid~\cite{ye2024asteroid} employs a hybrid pipeline parallelism strategy using PP and DP, partitioning layers to improve throughput under the resource-limited edge scenarios. 
Confidant~\cite{chen2025confidant} dynamically partitions LLMs based on the heterogeneous memory and develops a pipeline training mechanism to ensure efficient distributed training. 
SplitFrozen~\cite{ma2025splitfrozen} partitions LLMs into frozen and fine-tuning layers, optimizing backward propagation across heterogeneous accelerators. 
RingAda~\cite{li2025ringada} proposes a pipeline parallelism with a ring topology, allowing for early-exit of backward propagation at the specific layer, thereby accelerating fine-tuning. 
\rev{\attname incorporates the different workloads of forward-only and
backpropagation-based updates into layer placement and pipeline
scheduling, together with their activation-memory requirements.}

\subsection{Zeroth-order Optimization}
\rev{Zeroth-order optimization estimates gradients from perturbed loss
evaluations~\cite{chen2023deepzero,lu2025mobiedit,tan2025perturbation,
ling2024convergence,qin2024federated,talaei2025hybrid}.} 
Since zeroth-order optimization eliminates the need for backward propagation, it significantly reduces the memory overhead on edge devices.
FedKSeed~\cite{qin2024federated} employs zeroth-order optimization with a finite set of random seeds to fine-tune the  billion-sized LLMs in the federated learning scenarios.
\rev{FwdLLM~\cite{xu2024fwdllm} develops a federated fine-tuning system
using perturbed inferences.}
MobiEdit~\cite{lu2025mobiedit} fuses knowledge editing and the zeroth-order optimization to enable efficient LLM personalization on mobile devices.
\rev{HDO~\cite{talaei2025hybrid} studies decentralized optimization among learners with first- and zeroth-order capabilities.
\attname addresses the partitioning and scheduling of one model across heterogeneous accelerators, accounting for clean training, repeated full-model perturbed forwards, and local early-exit supervision. 
Its analysis links these forward workloads to modeled latency and to the bias and variance of the combined update.}

\section{Conclusion}
\label{sec:concolusion}
We presented \attname, a hybrid pipeline parallelism that combines forward-only zeroth-order optimization on e-NPUs with first-order optimization on e-GPUs for collaborative LLM fine-tuning. We developed a cost model and a layer partition planner that jointly searches the NPU/GPU boundary and computation and communication time limits, using two dynamic programs to minimize modeled iteration latency. We further introduced a zeroth-order early-exit mechanism that exploits idle e-NPU time to obtain additional gradient estimates without involving e-GPUs. Our convergence analysis characterizes the combined updates and establishes a stationarity bound with explicit bias and variance terms. Experiments on LLaMA-3.2-3B and LLaMA-3.1-8B demonstrate that \attname achieves up to 1.8$\times$ higher throughput, reduces time to target performance by up to 46.9\%, and improves computation utilization by up to 27.7\% compared with Asteroid, while maintaining comparable task performance.







\bibliographystyle{IEEEtran}
\begingroup
\let\TMCplainbibitem\bibitem
\renewcommand{\bibitem}[1]{%
  \normalcolor\TMCplainbibitem{#1}%
  \def\TMCbibkey{#1}\def\TMCnewref{elhoushi2024layerskip}%
  \ifx\TMCbibkey\TMCnewref\revisioncolor\fi}
\bibliography{example_paper}
\endgroup

\vspace{11pt}


\begin{IEEEbiography}[{\includegraphics[width=1in,height=1.25in,clip,keepaspectratio]{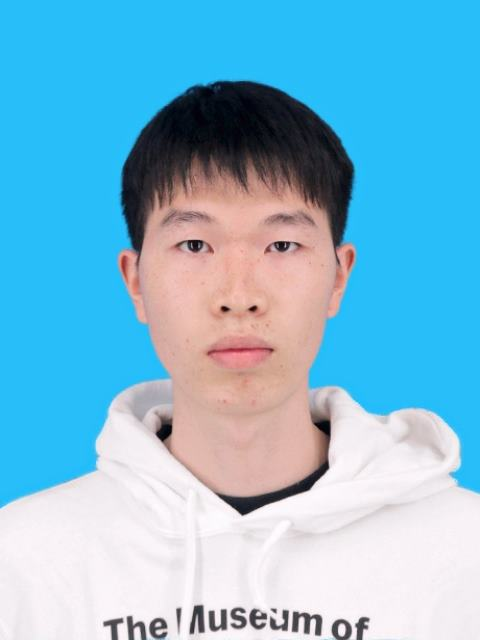}}]{Yan Li} is currently a PhD student in the School of Computer Science and Technology, Shandong University. He received his B.S. degree in Shandong University. His research interests include on-device collaborative learning and distributed systems.
\end{IEEEbiography}
\vspace{-30pt}
\begin{IEEEbiography}[{\includegraphics[width=1in,height=1.25in,clip,keepaspectratio]{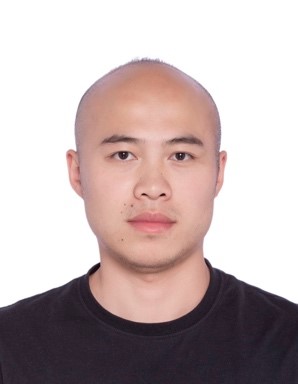}}]{Xiao Zhang} is now an associate professor in the School of Computer Science and Technology, Shandong University. His research interests include distributed learning and federated learning. He has published more than 70 papers in the prestigious refereed journals and conference proceedings, such as IEEE Transactions on Knowledge and Data Engineering, IEEE Transactions on Mobile Computing, ACM SIGKDD, ICML, NeurIPS, and UBICOMP. 
\end{IEEEbiography}
\vspace{-30pt}
\begin{IEEEbiography}[{\includegraphics[width=1in,height=1.25in,clip,keepaspectratio]{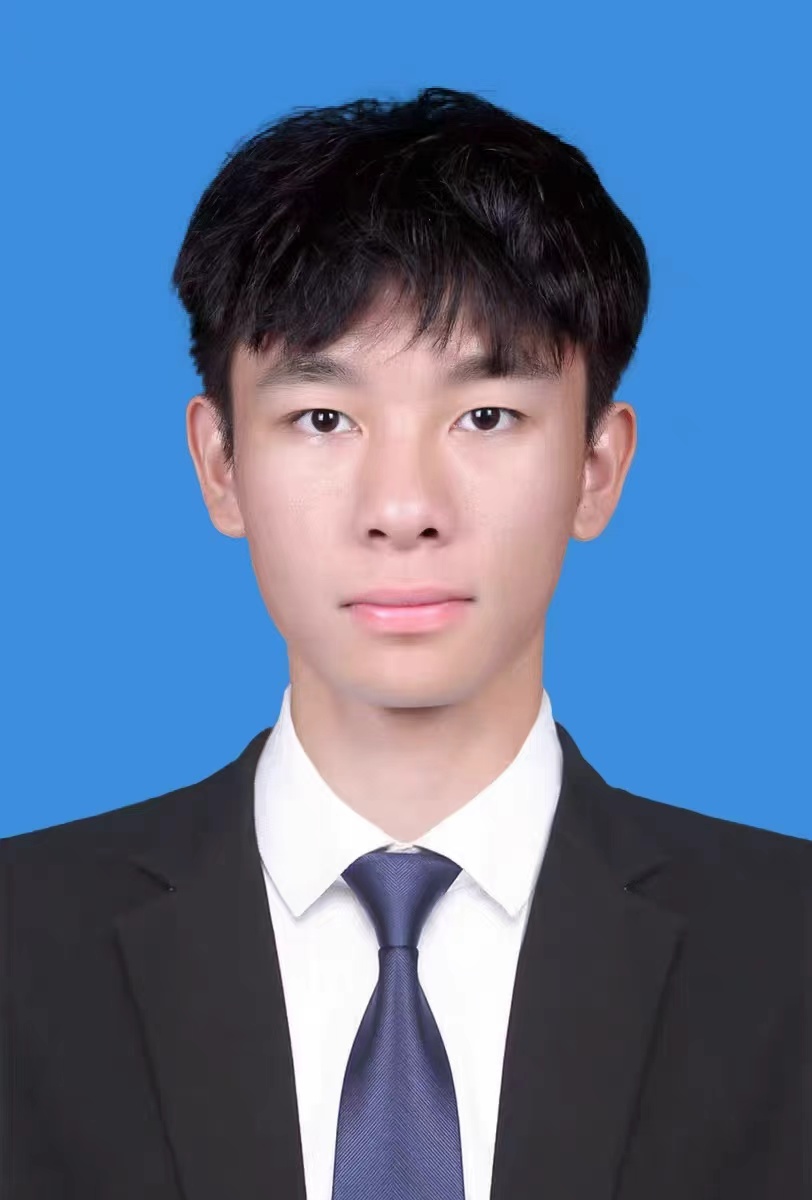}}]{Tianen Song} is currently pursuing the M.S. degree with the School of Computer Science and Technology, Shandong University. He received his B.S. degree in Shandong University. His research interests include diffusion model and distributed systems.
\end{IEEEbiography}
\vspace{-30pt}
\begin{IEEEbiography}[{\includegraphics[width=1in,height=1.25in,clip,keepaspectratio]{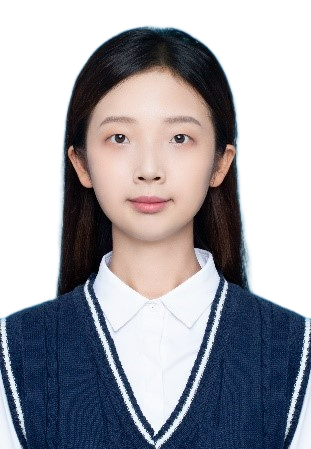}}]{Mingyi Li} is currently a PhD student in the School of Computer Science and Technology, Shandong University. She received her B.S. degree in Shandong University. Her research interests include distributed collaborative Learning and the theoretical optimization of distributed algorithms.
\end{IEEEbiography}
\vspace{-30pt}
\begin{IEEEbiography}[{\includegraphics[width=1in,height=1.25in,clip,keepaspectratio]{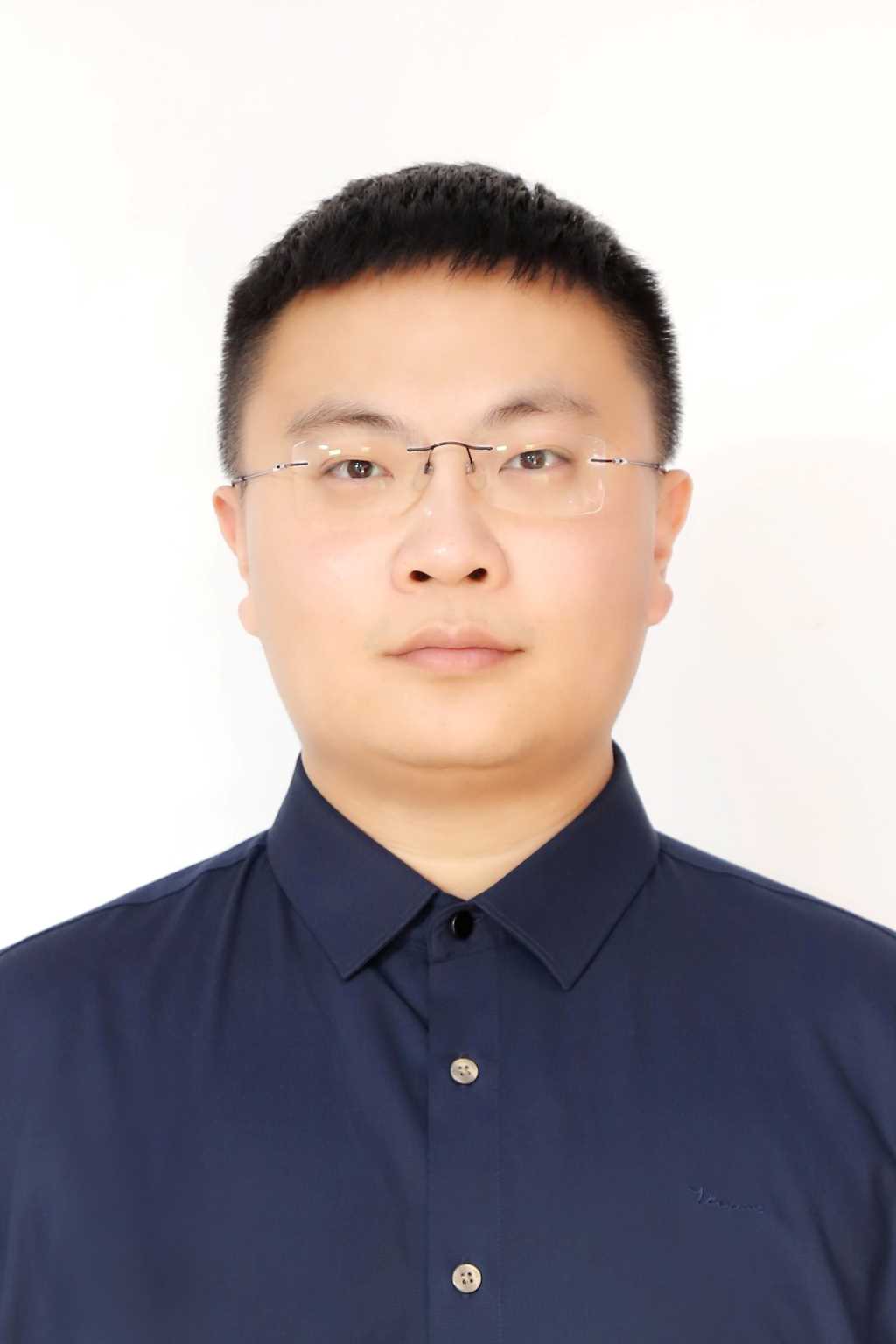}}]{Mengbai Xiao} received the PhD degree in computer science from George Mason University, in 2018, and the MS degree in software engineering from the University of Science and Technology of China, in 2011. He is a professor at the School of Computer Science and Technology, Shandong University, China. He was a postdoctoral researcher with the HPCS Lab, Ohio State University. His research interests include multimedia systems, parallel and distributed systems. He has published papers in prestigious conferences such as ACM Multimedia, ACM ICS, IEEE ICDE, IEEE ICDCS.
\end{IEEEbiography}
\vspace{-30pt}
\begin{IEEEbiography}[{\includegraphics[width=1in,height=1.25in,clip,keepaspectratio]{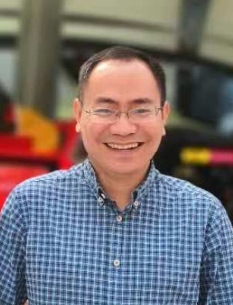}}]{Xu Chen} received the PhD degree in information engineering from the Chinese University of
Hong Kong, in 2012. He is a full professor with
Sun Yat-sen University, Guangzhou, China, and the
vice director of National and Local Joint Engineering Laboratory. His research interests include edge
computing, edge intelligence, edge robotics, AI for
networking, mobile social networks game theory,
deep learning, dynamic optimization, and resource
allocation.
\end{IEEEbiography}
\vspace{-30pt}
\begin{IEEEbiography}[{\includegraphics[width=1in,height=1.25in,clip,keepaspectratio]{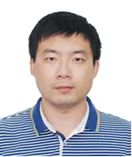}}]{Dongxiao Yu} received the B.S. degree in 2006 from the School of Mathematics, Shandong University and the Ph.D degree in 2014 from the Department of Computer Science, The University of Hong Kong. He became an associate professor in the School of Computer Science and Technology, Huazhong University of Science and Technology, in 2016. He is currently a professor in the School of Computer Science and Technology, Shandong University. His research interests include edge intelligence, distributed computing and data mining.
\end{IEEEbiography}



\vfill
\clearpage
\appendices
\section{\rev{Convergence Analysis}}
\label{appendix:convergence}
\begin{revisionblock}
For the pretrained model $\Theta$, let
$\theta=(\theta_N,\theta_G)$ collect the trainable PEFT parameters on
e-NPUs and e-GPUs, respectively, with $\theta_N\in\mathbb R^d$.
The fixed model $\Theta$ is omitted from the loss notation as in
Sec.~\ref{sec:preliminary}. For a fixed exit and frozen output
head, define
\begin{align}
\mathcal L(\theta)&=\mathbb E_{\mathcal B}\mathcal L(\theta;\mathcal B),
&\mathcal L'(\theta_N)&=\mathbb E_{\mathcal B}\mathcal L'(\theta_N;\mathcal B),\nonumber\\
J(\theta)&=\mathcal L(\theta)+\mathcal L'(\theta_N).
\label{eq:conv_objective}
\end{align}
The two losses use the same task criterion and targets. For
$\mathcal B_t=\{b_1,\ldots,b_M\}$, write
$\mathcal L(\theta;\mathcal B_t)=M^{-1}\sum_{m=1}^{M}\mathcal L(\theta;b_m)$.
At a common parameter snapshot, the update is
\begin{align}
G_t&=\frac1{MQ}\sum_{m=1}^{M}\sum_{q=1}^{Q}\nonumber\\
&\quad\frac{\mathcal L(\theta_{N,t}+\mu z_{m,q},\theta_{G,t};b_m)
      -\mathcal L(\theta_t;b_m)}{\mu}z_{m,q},
\label{eq:conv_full_estimator}\\
H_t&=\frac1{Q'_t}\sum_{q=1}^{Q'_t}
\frac{\mathcal L'(\theta_{N,t}+\nu w_q;\mathcal B'_{t,q})
     -\mathcal L'(\theta_{N,t};\mathcal B'_{t,q})}{\nu}w_q,
\label{eq:conv_exit_estimator}\\
g_{N,t}&=G_t+H_t,\qquad
g_{G,t}=\nabla_{\theta_G}\mathcal L(\theta_t;\mathcal B_t),\nonumber\\
\theta_{N,t+1}&=\theta_{N,t}-\eta g_{N,t},\qquad
\theta_{G,t+1}=\theta_{G,t}-\eta g_{G,t}.
\label{eq:conv_update}
\end{align}
Here $z_{m,q}$ is the $q$-th Gaussian perturbation direction for micro-batch $b_m$. The set $\mathcal B'_{t,q}$ contains the completed micro-batches
for direction $q$, and $Q'_t$ is the number of contributing local directions.
Assume $Q'_t\geq Q'\geq1$, where $Q'$ is a uniform lower bound.
Write $g_t=(g_{N,t},g_{G,t})$. Model-side randomness is matched within
each finite-difference pair. Let $\mathbb E_t$ and $\operatorname{Var}_t$
condition on the iteration history, with
$\operatorname{Var}(X)=\mathbb E\|X-\mathbb EX\|^2$.
The operators $\mathbb E_{z,w}$ and $\operatorname{Var}_{z,w}$ average
over the directions with all sampled data and the number of sampled directions held fixed.

\begin{assumption}[Smoothness]
$J\geq J_*$, and
\begin{align*}
\|\nabla J(\theta)-\nabla J(\widetilde\theta)\|
&\leq S\|\theta-\widetilde\theta\|,\\
\|\nabla\mathcal L(\theta)-\nabla\mathcal L(\widetilde\theta)\|
&\leq S\|\theta-\widetilde\theta\|.
\end{align*}
For almost every batch, micro-batch, or completed subset $\mathcal B$, the sample
losses satisfy, on the domain of evaluation,
\begin{align*}
&\|\nabla_{\theta_N}\mathcal L(\theta;\mathcal B)
        -\nabla_{\theta_N}\mathcal L(\widetilde{\theta}_N,\theta_G;\mathcal B)\|
\leq L_f\|\theta_N-\widetilde{\theta}_N\|,\\
&\|\nabla\mathcal L'(\theta_N;\mathcal B)
        -\nabla\mathcal L'(\widetilde{\theta}_N;\mathcal B)\|
\leq L_e\|\theta_N-\widetilde{\theta}_N\|.
\end{align*}
\end{assumption}

\begin{assumption}[Sampling and stochastic gradients]
Conditional on the history, the Gaussian directions are mutually
independent and independent of the sampled data, completed sets, and
number of sampled directions. Differentiation and expectation are interchangeable.
Sampling the completed micro-batches preserves the task-gradient expectation:
\begin{align*}
\mathbb E_t\nabla\mathcal L(\theta_t;\mathcal B_t)
&=\nabla\mathcal L(\theta_t),\\
\mathbb E_t\!\left[\frac1{Q'_t}\sum_{q=1}^{Q'_t}
 \nabla\mathcal L'(\theta_{N,t};\mathcal B'_{t,q})\right]
&=\nabla\mathcal L'(\theta_{N,t}).
\end{align*}
Define the corresponding exact batch update
\begin{equation}
q_t=\begin{pmatrix}
\begin{aligned}
&\nabla_{\theta_N}\mathcal L(\theta_t;\mathcal B_t)\\
&\quad+\frac{1}{Q'_t}\sum_{q=1}^{Q'_t}
       \nabla\mathcal L'(\theta_{N,t};\mathcal B'_{t,q})
\end{aligned}\\[.4em]
\nabla_{\theta_G}\mathcal L(\theta_t;\mathcal B_t)
\end{pmatrix},
\label{eq:conv_batch_gradient}
\end{equation}
so that $\mathbb E_tq_t=\nabla J(\theta_t)$. Assume uniformly that
\begin{align}
\mathbb E_t\!\left[\frac1M\sum_{m=1}^{M}
 \|\nabla_{\theta_N}\mathcal L(\theta_t;b_m)\|^2\right]
&\leq G_f^2,\nonumber\\
\mathbb E_t\!\left[\frac1{Q'_t}\sum_{q=1}^{Q'_t}
 \|\nabla\mathcal L'(\theta_{N,t};\mathcal B'_{t,q})\|^2\right]
&\leq G_e^2,\nonumber\\
\mathbb E_t\|q_t-\nabla J(\theta_t)\|^2&\leq\sigma^2.
\label{eq:conv_sample_variance}
\end{align}
\end{assumption}

\begin{proof}[Proof of Theorem~\ref{thm:hybrid_convergence}]
For an $L$-smooth function $\ell$, let
$U_r(z)=[\ell(\theta_N+rz)-\ell(\theta_N)]z/r$, $z\sim\mathcal N(0,I_d)$,
and $\ell_r(\theta_N)=\mathbb E_z\ell(\theta_N+rz)$. Gaussian integration by parts gives
\begin{align*}
\mathbb E_zU_r
&=\frac1r\mathbb E_z[\ell(\theta_N+rz)z]
  -\frac{\ell(\theta_N)}r\mathbb E_z z\\
&=\mathbb E_z\nabla\ell(\theta_N+rz)=\nabla\ell_r(\theta_N),\\
\|\nabla\ell_r(\theta_N)-\nabla\ell(\theta_N)\|
&\leq\mathbb E_z\|\nabla\ell(\theta_N+rz)-\nabla\ell(\theta_N)\|\\
&\leq Lr\mathbb E\|z\|\leq Lr\sqrt d.
\end{align*}
Taylor's inequality yields, for $a=\nabla\ell(\theta_N)$,
\begin{equation*}
U_r(z)=zz^Ta+R(z),\qquad
\|R(z)\|\leq\tfrac12Lr\|z\|^3.
\end{equation*}
Using $\mathbb E\|zz^Ta-a\|^2=(d+1)\|a\|^2$ and
$\mathbb E\|z\|^6=\kappa_d=d(d+2)(d+4)$,
\begin{align}
\operatorname{Var}_z(U_r)
&\leq2\operatorname{Var}_z(zz^Ta)+2\operatorname{Var}_z(R)\nonumber\\
&\leq2\mathbb E\|zz^Ta-a\|^2+2\mathbb E\|R\|^2\nonumber\\
&\leq2(d+1)\|a\|^2+\tfrac12L^2r^2\mathbb E\|z\|^6\nonumber\\
&=2(d+1)\|\nabla\ell(\theta_N)\|^2+\tfrac12L^2r^2\kappa_d.
\label{eq:conv_gaussian_moments}
\end{align}
For $Q$ independent directions,
\begin{align*}
\operatorname{Var}\!\left(\frac1Q\sum_{q=1}^QU_r(z_q)\right)
&=\frac1{Q^2}\sum_{q=1}^Q\operatorname{Var}(U_r(z_q))\\
&=\frac1Q\operatorname{Var}(U_r).
\end{align*}
Define
\begin{align}
\beta&=\sqrt d\,(L_f\mu+ L_e\nu),\nonumber\\
V&=2(d+1)\left(\frac{G_f^2}{MQ}+\frac{G_e^2}{Q'}\right)
 +(\sigma+\beta)^2\nonumber\\
&\quad+\frac{\kappa_d}{2}
\left(\frac{L_f^2\mu^2}{MQ}+\frac{L_e^2\nu^2}{Q'}\right).
\label{eq:conv_constants}
\end{align}
For each realized set of completed data, the smoothing bounds give
\begin{align*}
\|\mathbb E_{z,w}g_t-q_t\|
&\leq\sqrt d\,L_f\mu+\sqrt d\,L_e\nu=\beta,\\
\|\mathbb E_tg_t-\nabla J(\theta_t)\|
&=\|\mathbb E_t[\mathbb E_{z,w}g_t-q_t]\|\\
&\leq\mathbb E_t\|\mathbb E_{z,w}g_t-q_t\|\leq\beta.
\end{align*}
For the two direction-variance terms,
\begin{align*}
\mathbb E_t\operatorname{Var}_z(G_t)
&\leq\frac{2(d+1)}{M^2Q}\sum_{m=1}^{M}
       \mathbb E_t\|\nabla_{\theta_N}\mathcal L(\theta_t;b_m)\|^2\\
&\quad+\frac{\kappa_dL_f^2\mu^2}{2MQ}\\
&\leq\frac{2(d+1)G_f^2}{MQ}+\frac{\kappa_dL_f^2\mu^2}{2MQ},\\
\mathbb E_t\operatorname{Var}_w(H_t)
&\leq2(d+1)\mathbb E_t\!\left[\frac1{(Q'_t)^2}
 \sum_{q=1}^{Q'_t}\|\nabla\mathcal L'(\theta_{N,t};\mathcal B'_{t,q})\|^2\right]\\
&\quad+\frac{\kappa_dL_e^2\nu^2}{2}\mathbb E_t\frac1{Q'_t}\\
&\leq\frac{2(d+1)}{Q'}\mathbb E_t\!\left[\frac1{Q'_t}
 \sum_{q=1}^{Q'_t}\|\nabla\mathcal L'(\theta_{N,t};\mathcal B'_{t,q})\|^2\right]\\
&\quad+\frac{\kappa_dL_e^2\nu^2}{2Q'}\\
&\leq\frac{2(d+1)G_e^2}{Q'}+\frac{\kappa_dL_e^2\nu^2}{2Q'}.
\end{align*}
By independence of the directions,
\begin{align*}
\mathbb E_t\operatorname{Var}_{z,w}(g_t)
&=\mathbb E_t\operatorname{Var}_z(G_t)
  +\mathbb E_t\operatorname{Var}_w(H_t).
\end{align*}
Centering and Minkowski's inequality give
\begin{align*}
\sqrt{\operatorname{Var}_t(\mathbb E_{z,w}g_t)}
&\leq\left(\mathbb E_t
       \|\mathbb E_{z,w}g_t-\nabla J(\theta_t)\|^2\right)^{1/2}\\
&\leq\left(\mathbb E_t\|q_t-\nabla J(\theta_t)\|^2\right)^{1/2}\\
&\quad+\left(\mathbb E_t\|\mathbb E_{z,w}g_t-q_t\|^2\right)^{1/2}\\
&\leq\sigma+\beta.
\end{align*}
Hence, by the law of total variance,
\begin{align*}
\operatorname{Var}_t(g_t)
&=\mathbb E_t\operatorname{Var}_{z,w}(g_t)
  +\operatorname{Var}_t(\mathbb E_{z,w}g_t)\leq V.
\end{align*}
In particular,
\begin{align}
&m_{N,t}:=\mathbb E_tg_{N,t}=\nabla_{\theta_N}J(\theta_t)+e_{N,t},\nonumber\\
&\|e_{N,t}\|\leq\beta,\qquad\mathbb E_t(g_{N,t}-m_{N,t})=0,\nonumber\\
&\mathbb E_tg_{G,t}=\nabla_{\theta_G}J(\theta_t),\nonumber\\
&\operatorname{Var}_t(g_{N,t})+\operatorname{Var}_t(g_{G,t})
=\operatorname{Var}_t(g_t)\leq V.
\label{eq:conv_update_moments}
\end{align}

By $S$-smoothness,
\begin{align}
&\mathbb E_t[J(\theta_{t+1})-J(\theta_t)]\nonumber\\
&\quad\leq\underbrace{\mathbb E_t\langle\nabla_{\theta_N}J(\theta_t),
                              \theta_{N,t+1}-\theta_{N,t}\rangle}_{U_N}\nonumber\\
&\qquad\quad+\underbrace{\tfrac S2\mathbb E_t\|\theta_{N,t+1}-\theta_{N,t}\|^2}_{V_N}\nonumber\\
&\qquad\quad+\underbrace{\mathbb E_t\langle\nabla_{\theta_G}J(\theta_t),
                              \theta_{G,t+1}-\theta_{G,t}\rangle}_{U_G}\nonumber\\
&\qquad\quad+\underbrace{\tfrac S2\mathbb E_t\|\theta_{G,t+1}-\theta_{G,t}\|^2}_{V_G}.
\label{eq:conv_four_terms}
\end{align}
To bound $U_N$,
\begin{align}
U_N&=\mathbb E_t\langle\nabla_{\theta_N}J(\theta_t),\theta_{N,t+1}-\theta_{N,t}\rangle\nonumber\\
&=-\eta\mathbb E_t\langle\nabla_{\theta_N}J(\theta_t),G_t+H_t\rangle\nonumber\\
&=-\eta\mathbb E_t\langle\nabla_{\theta_N}J(\theta_t),
                          m_{N,t}+(g_{N,t}-m_{N,t})\rangle\nonumber\\
&=-\eta\langle\nabla_{\theta_N}J(\theta_t),m_{N,t}\rangle\nonumber\\
&=-\eta\|\nabla_{\theta_N}J(\theta_t)\|^2
  -\eta\langle\nabla_{\theta_N}J(\theta_t),e_{N,t}\rangle\nonumber\\
&=-\frac\eta2\|\nabla_{\theta_N}J(\theta_t)\|^2
  -\frac\eta2\|m_{N,t}\|^2+\frac\eta2\|e_{N,t}\|^2\nonumber\\
&\leq-\frac\eta2\|\nabla_{\theta_N}J(\theta_t)\|^2
      -\frac\eta2\|m_{N,t}\|^2+\frac\eta2\beta^2.
\label{eq:conv_zo_linear}
\end{align}
The last equality uses
$2\langle a,b\rangle=\|a\|^2+\|b\|^2-\|a-b\|^2$.

To bound $V_N$,
\begin{align}
V_N&=\frac S2\mathbb E_t\|\theta_{N,t+1}-\theta_{N,t}\|^2\nonumber\\
&=\frac{S\eta^2}{2}\mathbb E_t\|G_t+H_t\|^2\nonumber\\
&=\frac{S\eta^2}{2}\mathbb E_t
       \|m_{N,t}+(g_{N,t}-m_{N,t})\|^2\nonumber\\
&=\frac{S\eta^2}{2}\left[\|m_{N,t}\|^2
                     +\mathbb E_t\|g_{N,t}-m_{N,t}\|^2\right]\nonumber\\
&\quad+S\eta^2\langle m_{N,t},\mathbb E_t(g_{N,t}-m_{N,t})\rangle\nonumber\\
&=\frac{S\eta^2}{2}\left[\|m_{N,t}\|^2
                     +\operatorname{Var}_t(g_{N,t})\right].
\label{eq:conv_zo_quadratic}
\end{align}
To bound $U_G$,
\begin{align}
U_G&=\mathbb E_t\langle\nabla_{\theta_G}J(\theta_t),\theta_{G,t+1}-\theta_{G,t}\rangle\nonumber\\
&=-\eta\mathbb E_t\langle\nabla_{\theta_G}J(\theta_t),
                    \nabla_{\theta_G}\mathcal L(\theta_t;\mathcal B_t)\rangle\nonumber\\
&=-\eta\langle\nabla_{\theta_G}J(\theta_t),
                    \mathbb E_t\nabla_{\theta_G}\mathcal L(\theta_t;\mathcal B_t)\rangle\nonumber\\
&=-\eta\|\nabla_{\theta_G}J(\theta_t)\|^2
  -\eta\langle\nabla_{\theta_G}J(\theta_t),
                    \mathbb E_tg_{G,t}-\nabla_{\theta_G}J(\theta_t)\rangle\nonumber\\
&=-\eta\|\nabla_{\theta_G}J(\theta_t)\|^2.
\label{eq:conv_fo_linear}
\end{align}
To bound $V_G$,
\begin{align}
V_G&=\frac S2\mathbb E_t\|\theta_{G,t+1}-\theta_{G,t}\|^2\nonumber\\
&=\frac{S\eta^2}{2}\mathbb E_t
       \|\nabla_{\theta_G}\mathcal L(\theta_t;\mathcal B_t)\|^2\nonumber\\
&=\frac{S\eta^2}{2}\mathbb E_t
       \|\nabla_{\theta_G}J(\theta_t)+(g_{G,t}-\nabla_{\theta_G}J(\theta_t))\|^2\nonumber\\
&=\frac{S\eta^2}{2}\left[\|\nabla_{\theta_G}J(\theta_t)\|^2
                  +\mathbb E_t\|g_{G,t}-\nabla_{\theta_G}J(\theta_t)\|^2\right]\nonumber\\
&\quad+S\eta^2\langle\nabla_{\theta_G}J(\theta_t),
                      \mathbb E_tg_{G,t}-\nabla_{\theta_G}J(\theta_t)\rangle\nonumber\\
&=\frac{S\eta^2}{2}\left[\|\nabla_{\theta_G}J(\theta_t)\|^2
                  +\operatorname{Var}_t(g_{G,t})\right].
\label{eq:conv_fo_quadratic}
\end{align}
Combining the four terms with Eq.~\eqref{eq:conv_update_moments},
\begin{align}
&\mathbb E_t[J(\theta_{t+1})-J(\theta_t)]\nonumber\\
&\quad\leq U_N+V_N+U_G+V_G\nonumber\\
&\quad\leq-\frac\eta2\|\nabla_{\theta_N}J(\theta_t)\|^2
 -\eta\left(1-\frac{S\eta}{2}\right)\|\nabla_{\theta_G}J(\theta_t)\|^2\nonumber\\
&\qquad\quad-\frac\eta2(1-S\eta)\|m_{N,t}\|^2
 +\frac\eta2\beta^2+\frac{S\eta^2}{2}V\nonumber\\
&\quad\leq-\frac\eta2\|\nabla J(\theta_t)\|^2
 +\frac\eta2\beta^2+\frac{S\eta^2}{2}V,
\label{eq:conv_single_step}
\end{align}
where $0<\eta\leq1/S$. Taking total expectations and summing,
\begin{align*}
&\frac\eta2\sum_{t=0}^{T-1}\mathbb E\|\nabla J(\theta_t)\|^2\\
&\leq\sum_{t=0}^{T-1}\bigl[\mathbb EJ(\theta_t)-\mathbb EJ(\theta_{t+1})\bigr]
  +\frac{\eta T}{2}\beta^2+\frac{S\eta^2T}{2}V\\
&=J(\theta_0)-\mathbb EJ(\theta_T)
  +\frac{\eta T}{2}\beta^2+\frac{S\eta^2T}{2}V\\
&\leq J(\theta_0)-J_*+\frac{\eta T}{2}\beta^2+\frac{S\eta^2T}{2}V.
\end{align*}
Dividing by $\eta T/2$ proves
\begin{align}
\frac1T\sum_{t=0}^{T-1}\mathbb E\|\nabla J(\theta_t)\|^2
&\leq\frac{2[J(\theta_0)-J_*]}{\eta T}+\beta^2+S\eta V.
\label{eq:conv_bound_appendix}
\end{align}
\end{proof}

\begin{remark}[Convergence rate]
For fixed $d,M,Q,Q'$, with $Q'$ the lower bound on the number of early-exit perturbation directions,
and uniform moment constants,
$\eta=\Theta(T^{-1/2})$ gives
$O(T^{-1/2})+O(d(L_f\mu+ L_e\nu)^2)$ stationarity.
Choosing $d\mu^2,d\nu^2=O(T^{-1/2})$ yields the $O(T^{-1/2})$ rate;
fixed radii leave the explicit $\beta^2$ term.
\end{remark}

\begin{remark}[Number of early-exit perturbation directions]
The conditional local direction-variance bound contains the averaging
factor $1/Q'_t$; its uniform bound in $V$ uses $1/Q'$. The local contribution to
$\beta$ scales as $\nu$. Noise from the completed-micro-batch
selection remains in the batch-variance bound $\sigma^2$. If the early-exit forward passes finish
within the e-NPU idle interval, this gain does not extend the iteration.
\end{remark}

\par\penalty0
\begin{samepage}
\begin{remark}[Influence on the full-model objective]
Since $\nabla\mathcal L=\nabla J-(\nabla\mathcal L',0)$,
at a stationary point of $J$,
\begin{equation}
\nabla_{\theta_N}\mathcal L(\theta)=-\nabla\mathcal L'(\theta_N),
\qquad\nabla_{\theta_G}\mathcal L(\theta)=0.
\label{eq:conv_stationary_relation}
\end{equation}
Moreover, Jensen's inequality gives
\begin{align*}
\|\nabla\mathcal L'(\theta_{N,t})\|^2
&=\left\|\mathbb E_t\!\left[\frac1{Q'_t}\sum_{q=1}^{Q'_t}
                 \nabla\mathcal L'(\theta_{N,t};\mathcal B'_{t,q})\right]\right\|^2\\
&\leq\mathbb E_t\!\left[\frac1{Q'_t}\sum_{q=1}^{Q'_t}
                 \|\nabla\mathcal L'(\theta_{N,t};\mathcal B'_{t,q})\|^2\right]\leq G_e^2,\\
\|\nabla\mathcal L(\theta_t)\|^2
&\leq2\|\nabla J(\theta_t)\|^2+2\|\nabla\mathcal L'(\theta_{N,t})\|^2\\
&\leq2\|\nabla J(\theta_t)\|^2+2G_e^2.
\end{align*}
Averaging and applying Eq.~\eqref{eq:conv_bound_appendix},
\begin{align}
\frac1T\sum_{t=0}^{T-1}\mathbb E\|\nabla\mathcal L(\theta_t)\|^2
&\leq\frac{4[J(\theta_0)-J_*]}{\eta T}+2\beta^2\nonumber\\
&\quad+2S\eta V+2G_e^2.
\label{eq:conv_full_task_bound}
\end{align}
The final term bounds the possible full-model stationarity residual
introduced by the early-exit loss. The linear term in its smoothness
bound expands as
\begin{align*}
-\eta\langle\nabla\mathcal L(\theta_t),\mathbb E_tg_t\rangle
&=-\eta\|\nabla\mathcal L(\theta_t)\|^2\\
&\quad-\eta\langle\nabla_{\theta_N}\mathcal L(\theta_t),
                              \nabla\mathcal L'(\theta_{N,t})\rangle\\
&\quad-\eta\langle\nabla_{\theta_N}\mathcal L(\theta_t),e_{N,t}\rangle.
\end{align*}
Positive alignment provides an additional first-order descent
contribution.
\end{remark}
\end{samepage}
\end{revisionblock}

\end{document}